\documentclass[aps,twocolumn,showpacs]{revtex4}
\usepackage{graphicx} 
\usepackage{caption}  
\usepackage{subcaption}
\usepackage{amsmath,color,ulem}
\usepackage{physics}
\usepackage{epsfig}
\usepackage{multirow}
\usepackage{float}
\usepackage{array} 
\usepackage{rotating}
\usepackage{booktabs} 
\usepackage{makecell}

\begin{document}

\title{Possible \(\Omega\)\(\Omega\)-like dibaryons with heavy quarks}
\author{Yuxuan Du$^1$}
\author{Shuwen Huang$^1$}
\author{Xinmei Zhu$^2$}\email[Contact author: ]{xmzhu@yzu.edu.cn}
\author{Hongxia Huang$^1$}\email[Contact author: ]{hxhuang@njnu.edu.cn}
\author{Jialun Ping$^1$}\email[ Contact author: ]{jlping@njnu.edu.cn}
\affiliation{$^1$Department of Physics, Nanjing Normal University, Nanjing, Jiangsu 210097, China}
\affiliation{$^2$Department of Physics, Yangzhou University, Yangzhou 225009, People's Republic of China}

	\begin{abstract}
	
	Inspired by the experimental discoveries of heavy $\Omega$ baryons, including $\Omega_c$, $\Omega_{cc}$, and $\Omega_b$, we systematically investigate the possible existence of $S$-wave heavy $\Omega\Omega$-like dibaryons with $J=0,1,2$ within the $SU(2)$ and $SU(3)$ chiral quark models (ChQM). The effective potentials, binding energies, and low-energy scattering properties are studied using the resonating group method and the Kohn–Hulthén–Kato variational method. In the $SU(3)$ ChQM, the calculations predict bound states in the $J=0$ $\Omega_Q\Omega_Q$ and $\Omega_Q^*\Omega_Q^*$ channels and the $J=1$ $\Omega_Q\Omega_Q^*$ channel ($Q=c,b$). Shallow bound states are also found in the $J=0$ $\Omega_{cc}^*\Omega_{cc}^*$, $\Omega_{bb}\Omega_{bb}$, and $\Omega_{bb}^*\Omega_{bb}^*$ channels. Furthermore, the $J=0$ $\Omega_{ccc}^*\Omega_{ccc}^*$ and $\Omega_{bbb}^*\Omega_{bbb}^*$ systems are predicted to be bound in both the $SU(2)$ and $SU(3)$ ChQMs. The analysis of their spatial structures suggests that these bound states exhibit molecular configurations.
	Further theoretical studies using different approaches may help clarify the existence and properties of these states and provide useful information for future experimental searches.

	\end{abstract}

	\maketitle
	
	\setcounter{totalnumber}{5}
	
	\section{\label{sec:introduction}Introduction}
	
	Baryon-baryon interactions constitute an important subject in hadron physics, as they govern the properties of atomic nuclei and provide a valuable means of investigating the underlying nature of the strong interaction. Dibaryons offer the most elementary systems for exploring the baryon-baryon interaction. Experimentally, the only well-established bound state of two baryons is the deuteron, with the binding energy of approximately 2.2 MeV \cite{hcu}. 
	In addition to the deuteron, the $d^*(2380)$ was proposed as a possible bound $\Delta\Delta$ dibaryon state in an early theoretical study by Dyson \cite{fd}. WASA-at-COSY Collaboration reported experimental evidence for the $d^*(2380)$ resonance with quantum numbers $I(J^P)=0(3^+)$ \cite{pa,paw,paww,pawwm}.
	Further discussions of this state are available in Refs. \cite{jtg,Yuan1999,jlp,ag,mba,h,Huang2015,
	Dong2015,Dong2016,Lu2017,Shi2019,Kim2020,Pan2023}. 
	Dibaryons containing strange quarks have attracted considerable research interest, particularly in $N\Omega$, $\Omega\Omega$. Experimental studies have provided evidence for the existence of $N\Omega$ state. In 2019, STAR Collaboration measured the $p$-$\Omega$ correlation function in Au+Au collisions at $\sqrt{s_{NN}}=200$ GeV. The results suggested a possible $p$-$\Omega$ bound state with a binding energy of 27 MeV \cite{ja}. In 2020, ALICE Collaboration investigated the strong interaction in the $p$-$\Omega$ system using the correlation function, providing insight into hadron–hadron interactions involving strange baryons \cite{ac}.
	
	Although the $\Omega\Omega$ system has not yet been observed experimentally, it has been extensively investigated using various theoretical approaches, including the chiral quark model (ChQM) combined with the resonating group method (RGM) \cite{zyz1,zyz2,qbl,lrd,lrd1,ldy,huang2020}, the quark delocalization color screening model (QDCSM) \cite{hrp}, and lattice QCD \cite{mi,hal,hal1,kmo}. 
	Early quark-model studies predicted relatively deeply bound $\Omega\Omega$ states. In 2000, Zhang $et~al$. investigated the structure and binding properties of the $\Omega\Omega$ system within the  $SU(3)$ ChQM and predicted a deeply bound $J^P=0^+$ state with a binding energy of approximately $100$ MeV \cite{zyz1}. Subsequently, Pang $et~al$. investigated the $\Omega\Omega$ interaction within the extended QDCSM, obtaining a binding energy of approximately $45$ MeV. They also found that the tensor-force-induced channel-coupling effect was relatively small \cite{hrp}.
	 HAL QCD Collaboration investigated the $\Omega\Omega$ interaction using lattice QCD simulations near the physical point and obtained a scattering length of approximately $4.6$ fm and an effective range of approximately $1.27$ fm. Their results indicated an overall attractive interaction and a shallow bound state with a binding energy of approximately $1.6$ MeV \cite{hal}. Subsequently, Morita $et~al$. employed the lattice QCD potential to investigate the femtoscopic correlations of the $\Omega\Omega$ system in heavy-ion collisions \cite{kmo}. Their study further explored the observable consequences of these baryon-baryon interactions through the corresponding correlation functions.
	Meanwhile, Huang $et~al$. revisited the $\Omega\Omega$ system within the QDCSM and ChQM frameworks, examining its binding properties and low-energy scattering behavior \cite{huang2020}. Their results showed that the $J^P=0^+$ system supports a bound state, whereas the other quantum-number systems considered are unbound. They also demonstrated that hidden-color channel coupling substantially enhances the binding in the ChQM. 
	Investigations of the $\Omega\Omega$ system have provided a natural exploration of analogous systems in the heavy-flavor sector. 

   Over the past few decades, charmed baryons have attracted considerable research interest. Among them, the $\Lambda_c^+$, $\Sigma_c$, and $\Xi_c$ baryons and their excited states have been investigated more extensively in experiments than the $\Omega_c^0$ baryon.
   Earlier experimental studies of the $\Omega_c^0$ baryon were limited by uncertainties in its mass and lifetime measurements  \cite{e687,dc,es,e6871,wa89,rae,rae1,fja}.
   Recently, LHCb collaboration has significantly improved the precision of the $\Omega_c^0$ mass and lifetime measurements, with the values of  $2695.28$ MeV and $276.5$ fs, respectively \cite{lhcb1,lhcb2}.
    The $\Omega_b$ baryon has also received significant attention from experimental researchers. Experimental investigations into the properties of the $\Omega_b^-$ baryon remain relatively few compared with the charmed $\Omega_c^0$ baryon. The $\Omega_b^-$ baryon was first observed by the D0 collaboration in 2008 and subsequently confirmed by the CDF Collaboration in 2009 \cite{d02008,cdf2009}. Recently, the LHCb Collaboration reported four narrow excited $\Omega_b^-$ structures and performed a precision mass measurement $6045.9 \pm 0.5 \pm 0.6$ MeV \cite{lhcb3,lhcb4}. In addition, significant progress has recently been made in the experimental study of doubly charmed baryons. The LHCb Collaboration first observed the doubly charmed baryon $\Xi_{cc}^{++}$ in 2017 through its decay into $\Lambda_c^+K^-\pi^+\pi^+$ \cite{lhcb5}. Its isospin partner $\Xi_{cc}^{+}$ is observed in 2026 by the LHCb Collaboration using Run 3 data through the $\Lambda_c^+K^-\pi^+$ decay channel \cite{lhcb6}.
    Meanwhile, LHCb Collaboration reported the first observation of the doubly charmed baryon $\Omega_{cc}^{+}$ through its decay into $\Omega_c^0\pi^+$, with $\Omega_c^0$ reconstructed in the $pK^-K^-\pi^+$ final state. The observed signal has a global significance of $8.7\sigma$, and its mass is measured to be $3725.9\pm1.0\pm0.2\pm0.4\pm0.6$ MeV/$c^2$ \cite{lhcb7}. This observation establishes the last missing member of the ground-state spin-$1/2$ SU(4)$_f$ baryon 20-plet predicted by the quark model, providing an important opportunity to investigate the spectroscopy of doubly heavy baryons.
    
   The experimental progress in heavy-baryon $\Omega$ has naturally motivated further investigations of $\Omega\Omega$ systems composed of heavy quarks. A primary motivation for these studies is the suppression of kinetic energy due to the larger reduced masses of heavy-baryon systems compared with their light-baryon counterparts. 
   Heavy-flavored di-$\Omega$ have been extensively investigated using various theoretical approaches, including lattice QCD \cite{pja,yl,nm,pm,pmj,nsd}, constituent quark model \cite{jm,full,jma,dcr,al,xz,pmh}, OBE model \cite{nlz,bya,mz}, the Bethe–Salpeter equation \cite{jjq}, and QCD sum rules \cite{zgw,xlc}. In lattice QCD calculations, Junnarkar $et~al$. predicted possible bound states in the $\Omega_c\Omega_{cc}$ and $\Omega_b\Omega_{bb}$ systems \cite{pja}, while Lyu $et~al$. reported a shallowly bound $\Omega_{ccc}\Omega_{ccc}$ system near the unitary regime \cite{yl}. Within QDCSM, Huang $et~al$. investigated the $\Omega_{ccc}\Omega_{ccc}$ and $\Omega_{bbb}\Omega_{bbb}$ systems and predicted $J^P=0^+$ bound states with binding energies of a few MeV \cite{full}.
   Subsequently, Deng investigated the role of quark-exchange effects and obtained similar bound-state predictions for both systems, with binding energies also on the order of several MeV \cite{dcr}. More recently, Martín-Higueras $et~al$. also predicted shallow bound states in the $J^P=0^+$ channels of both systems \cite{pmh}. In addition, studies based on OBE model have suggested the possible existence of $\Omega_c^*\Omega_c^*$ and $\Omega_{QQQ}\Omega_{QQQ}$ molecular bound states \cite{bya,mz}.
     However, Qi $et~al$. investigated the $\Omega_c\Omega_c$ and $\Omega_b\Omega_b$ systems using the Bethe–Salpeter equation but found no bound states within their framework \cite{jjq}. 
     
     Motivated by the experimental progress in the spectroscopy of $\Omega_c$, $\Omega_b$, and $\Omega_{cc}$ baryons, together with the theoretical developments in the study of di-$\Omega$ systems from the light to the heavy flavored sectors, we are interested in whether $\Omega\Omega$-like dibaryon systems containing heavy quarks can support bound states. Therefore, in present work, we systematically investigate ground-state $\Omega\Omega$-like systems containing heavy quarks within quark models.
    

    The paper is organized as follows: after the Introduction, section II introduces the theoretical framework and the corresponding model Hamiltonian. In Sec. III, we present our numerical results and discussions. Section IV is a brief summary.


\section{\label{Quark model and resonating group method}THE CHIRAL QUARK MODEL}
   Theoretical models play an essential role in investigating their possible existence and internal dynamics. The quark models widely employed by our group have proven to be effective in studying light and strange dibaryon candidates. Therefore, it is natural to apply these models to dibaryon systems containing heavy quarks.
  For the flavored $\Omega\Omega$-like dibaryons considered in this work, we use two various ChQMs \cite{hg,qb} to investigate the corresponding states: $SU(2)$ ChQM and $SU(3)$ ChQM.
  We also use the RGM \cite{jar} and generating coordinate method (GCM) \cite{dlh} to perform dynamical calculations of the six‑quark system, and the details of the computational approach are given in Ref.~\cite{yxd}.
  In this section, we will provide a brief introduction to the model.

	The ChQM has been widely applied to describe hadron spectra and hadron-hadron interactions. This model is constructed on the basis of dynamical chiral symmetry breaking \cite{ito}.
	  Here, we present only the Hamiltonian and the parameters used:
\begin{equation}
	H=\sum_{i=1}^6\left(m_i+\frac{p_i^2}{2m_i}\right)-T_c+\sum_{i<j}V_{ij},
	\label{eq:Hamiltonian}
\end{equation}
	\begin{equation}
		V_{ij} = V^{\text{CON}}(r_{ij})+V^{\text{OGE}}(r_{ij})+V^{\text{OBE}}(r_{ij})+ V^{\sigma}(r_{ij}), \\
	\end{equation}
	\begin{equation}
		V^{\text{CON}}(r_{ij})= -a_c \boldsymbol{\lambda_i} \cdot \boldsymbol{\lambda_j} \left[ r_{ij}^2 + V_0 \right], \label{eq:VCON} 
	\end{equation}
	\begin{align}
		V^{\text{OGE}}(r_{ij}) &= \frac{1}{4} \alpha_{s} \boldsymbol{\lambda_i} \cdot \boldsymbol{\lambda_j} \Bigg[ \frac{1}{r_{ij}}  	- \frac{\pi}{2} \delta(\boldsymbol{r_{ij}})  \nonumber \\
		         & \left( \frac{1}{m_i^2} + \frac{1}{m_j^2} + \frac{4\boldsymbol{\sigma}_i \cdot \boldsymbol{\sigma}_j}{3m_i m_j} \right) - \frac{3}{4m_i m_j r_{ij}^3} S_{ij} \Bigg], \\ \label{eq:VOGE}
		         S_{ij} &= \frac{(\boldsymbol{\sigma}_i \cdot \boldsymbol{r}_{ij})(\boldsymbol{\sigma}_j \cdot \boldsymbol{r}_{ij})}{r_{ij}^2} - \frac{1}{3} \boldsymbol{\sigma}_i \cdot \boldsymbol{\sigma}_j ,
	\end{align}
		
		\begin{align}
		V^{\text{OBE}}(r_{ij}) &=
		\nu_{\pi}(r_{ij})\sum_{a=1}^3 \lambda^{a}_i \cdot \lambda^{a}_j
		+ \nu_{K}(r_{ij})\sum_{a=4}^7 \lambda^{a}_i \cdot \lambda^{a}_j \nonumber \\
		&\quad + \nu_{\eta}(r_{ij})\left[
		\left(\lambda^{8}_i \cdot \lambda^{8}_j\right)\cos\theta_p
		- \left(\lambda^{0}_i \cdot \lambda^{0}_j\right)\sin\theta_p
		\right], \nonumber \\  \label{eq:VOBE}
		\end{align}
		\begin{align}
		\nu_{\chi}(r_{ij}) &= \frac{g^{2}_{\text{ch}}}{4\pi}\frac{m_{\chi}^2}{12m_{i}m_{j}}
		\frac{\Lambda_{\chi}^2}{\Lambda_{\chi}^2-m_{\chi}^2}m_\chi \Bigg\{
		\nonumber \\
		&\left[Y(m_{\chi} r_{ij}) - \frac{\Lambda_{\chi}^3}{m_{\chi}^3}Y(\Lambda_{\chi} r_{ij})\right] \boldsymbol{\sigma}_i \cdot \boldsymbol{\sigma}_j \nonumber \\
		&\quad + \left[H(m_{\chi} r_{ij}) - \frac{\Lambda_{\chi}^3}{m_\chi^3} H(\Lambda_{\chi} r_{ij})\right] S_{ij} \Bigg\}. \label{eq:nux} 	
	\end{align}
	Where $S_{ij}$ is the quark tensor operator. Since only $S$-wave states are considered in this work, the tensor force operator does not contribute.
  The symbol $\alpha_s$ in Eq.~(\ref{eq:VOGE}) represents the quark-gluon coupling constant. 
To account for the broad energy range from light to heavy quarks, 
we introduce an effective energy-dependent quark-gluon coupling constant $\alpha_s(\mu)$ \cite{jvi}, which is expressed as
\begin{equation}
\alpha_s(\mu)=
\frac{\alpha_0}
{\ln\left(\dfrac{\mu^2+\mu_0^2}{\Lambda_0^2}\right)}.
\end{equation}
Where $\mu$ is the reduced mass of the interacting quark pair.


For the $SU(2)$ ChQM, in which the $\sigma$ meson is restricted to exchange $u$ and $d$ quarks only, that is,
\begin{align}
		V^{\sigma}(r_{ij}) &= -\frac{g^{2}_{\text{ch}}}{4\pi}\frac{\Lambda_{\sigma}^{2}m_{\sigma}}{\Lambda_{\sigma}^{2}-m_{\sigma}^{2}}
		\left[Y(m_\sigma r_{ij}) - \frac{\Lambda_{\sigma}}{m_{\sigma}}Y(\Lambda_{\sigma} r_{ij})\right].  \label{eq:Vsigma}
		\end{align}\\
	In the $SU(3)$ ChQM, the full scalar-meson nonet is included. The scalar-meson exchange potentials retain the same functional form as those in the $SU(2)$ ChQM, but involve different flavor-operator structures \cite{hg}, as given below:
\begin{align}
V^{\sigma_a}(r_{ij})
&= \nu_{a_0}(r_{ij}) \sum_{a=1}^{3}
\lambda_i^a \cdot \lambda_j^a
+ \nu_{\kappa}(r_{ij}) \sum_{a=4}^{7}
\lambda_i^a \cdot \lambda_j^a \notag\\
&\quad + \nu_{f_0}(r_{ij}) \lambda_i^8 \cdot \lambda_j^8
+ \nu_{\sigma}(r_{ij}) \lambda_i^0 \cdot \lambda_j^0 ,
\\
\nu_k(r_{ij})
&= -\frac{g_{\mathrm{ch}}^2}{4\pi}
\frac{\Lambda_k^2 m_k}{\Lambda_k^2-m_k^2}
\left[
Y(m_k r_{ij})
-\frac{\Lambda_k}{m_k}Y(\Lambda_k r_{ij})
\right].
\end{align}
Where $k$= $a_0$, $\kappa$, $f_0$, and $\sigma$. In this way, the $\sigma$ meson is different from the $SU(2)$ ChQM. Actually, the $\sigma$ meson becomes an effective one in $SU(3)$ ChQM. The chiral coupling constant $g_{ch}$ can be derived from the $\pi NN$ coupling constant through
\begin{align}
\frac{g^{2}_{ch}}{4\pi}= \left(\frac{3}{5}\right)^{2}\frac{g^{2}_{\pi NN}}{4\pi}\frac{m^{2}_{u,d}}{m^{2}_{N}}.
       \end{align}

The model parameters used in the present work are taken from Ref.~\cite{huang2020} and are listed in Table~\ref{Model parameters}. The masses of the baryons fitted using these parameters are presented in Table~\ref{masses}.

\begin{table}[htbp]
\caption{The parameters of the two models.}
\label{Model parameters}
\begin{ruledtabular}
\begin{tabular}{lcc}
Parameter & SU(2) ChQM & SU(3) ChQM \\
\hline
$b$ (fm) & 0.518 & 0.518 \\
$m_u$ (MeV) & 313 & 313 \\
$m_d$ (MeV) & 313 & 313 \\
$m_s$ (MeV) & 536 & 573 \\
$m_c$ (MeV) & 1744 & 1676 \\
$m_b$ (MeV) &5100  & 5034  \\
$a_c$ (MeV) & 48.59 & 48.59 \\
$v_0$ (MeV) & $-1.2145$ & $-0.9610$ \\
$\alpha_0$ & 0.510 & 0.583 \\
$\Lambda_0$ ($\mathrm{fm}^{-1}$) & 1.525 & 1.616 \\
$\mu_0$ (MeV) & 445.808 & 422.430 \\
\end{tabular}
\end{ruledtabular}
\end{table}

\begin{table}[H]
    \centering
    \caption{The calculated masses (in MeV) of the baryons in
    ChQM. Experimental values are taken from the Particle Data
    Group \cite{jbw}, except for $\Omega_{cc}$, which is taken from Ref.~\cite{lhcb7}.}
    \label{masses}
    \begin{ruledtabular}
    \begin{tabular}{c*{8}{c}}

        & $N$ & $\Delta$ & $\Lambda$ & $\Sigma$
        & $\Sigma^*$ & $\Omega$ & $\Xi$ & $\Xi^*$ \\
        \hline
        \text{SU(3)ChQM} & 939 & 1232 & 1123 & 1267
        & 1344 & 1625 & 1398 & 1476 \\
        \text{SU(2)ChQM} & 939 & 1232 & 1138 & 1245
        & 1376 & 1621 & 1375 & 1506 \\
        \text{Exp} & 939 & 1233 & 1116 & 1189
        & 1385 & 1672 & 1315 & 1530 \\

        & $\Lambda_c$ & $\Sigma_c$ & $\Sigma^*_c$
        & $\Xi_c$ & $\Xi'_c$ & $\Xi^*_c$
        & $\Xi_{cc}$ & $\Omega_c$ \\
        \hline
        \text{SU(3)ChQM} & 2224 & 2395 & 2432 & 2522
        & 2557 & 2582 & 3630 & 2736 \\
        \text{SU(2)ChQM} & 2286 & 2465 & 2490 & 2537
        & 2613 & 2631 & 3744 & 2746 \\
        \text{Exp} & 2286 & 2455 & 2520 & 2467
        & 2578 & 2645 & 3621 & 2695 \\

        & $\Omega^*_c$ & $\Omega_{cc}$ & $\Omega^*_{cc}$
        & $\Omega^*_{ccc}$ & $\Lambda_b$ & $\Sigma_b$
        & $\Sigma^*_b$ & $\Xi_b$ \\
        \hline
        \text{SU(3)ChQM} & 2751 & 3840 & 3854 & 4936
        & 5567 & 5755 & 5767 & 5870 \\
        \text{SU(2)ChQM} & 2757 & 3895 & 3907 & 5069
        & 5622 & 5811 & 5820 & 5877 \\
        \text{Exp} & 2770 & 3726 & ... & ...
        & 5620 & 5811 & 5830 & 5792 \\

        & $\Xi'_b$ & $\Xi^*_b$ & $\Omega_b$
        & $\Omega^*_{b}$ & $\Omega_{bb}$
        & $\Omega^*_{bb}$ & $\Omega_{bbb}$ & \\
        \hline
        \text{SU(3)ChQM} & 5916 & 5924 & 6096 & 6100
        & 10554 & 10558 & 15000 & \\
        \text{SU(2)ChQM} & 5960 & 5966 & 6094 & 6097
        & 10591 & 10594 & 15112 & \\
        \text{Exp.} & 5935 & 5952 & 6046 & ...
        & ... & ... & ... & \\

    \end{tabular}
    \end{ruledtabular}
\end{table}

	\section{Results and Discussions}
	\label{11}
	
	 We investigate the $S$-wave heavy $\Omega\Omega$-like systems, including $\Omega^{(*)}_Q\Omega^{(*)}_Q$, $\Omega_{QQ}^{(*)}\Omega_{QQ}^{(*)}$, and $\Omega_{QQQ}^{(*)}\Omega_{QQQ}^{(*)}$ ($Q=c$, $b$), with $J=0,~1,~2$, within the $SU(2)$ and $SU(3)$ ChQMs.
	In the following discussion, we first examine the interactions between two baryons by evaluating the effective potential, and subsequently perform bound-state calculations to explore possible dibaryons. We also calculate the scattering phase shifts of the bound states, which may provide useful information for their future experimental searches. Finally, we analyze the spatial structures of the predicted bound states.

\subsection{Effective potentials}
\label{bound}

\begin{figure}[H]
	\centering
	\begin{subfigure}{1.0\linewidth}
		\centering
		\begin{minipage}[c]{0.02\linewidth}
			\centering
			\rotatebox{90}{$V(S_i)\,(\mathrm{MeV})$}
		\end{minipage}
		\hspace{-0.01\linewidth}
		\begin{minipage}[c]{0.9678\linewidth}
			\centering
			\includegraphics[width=\linewidth]{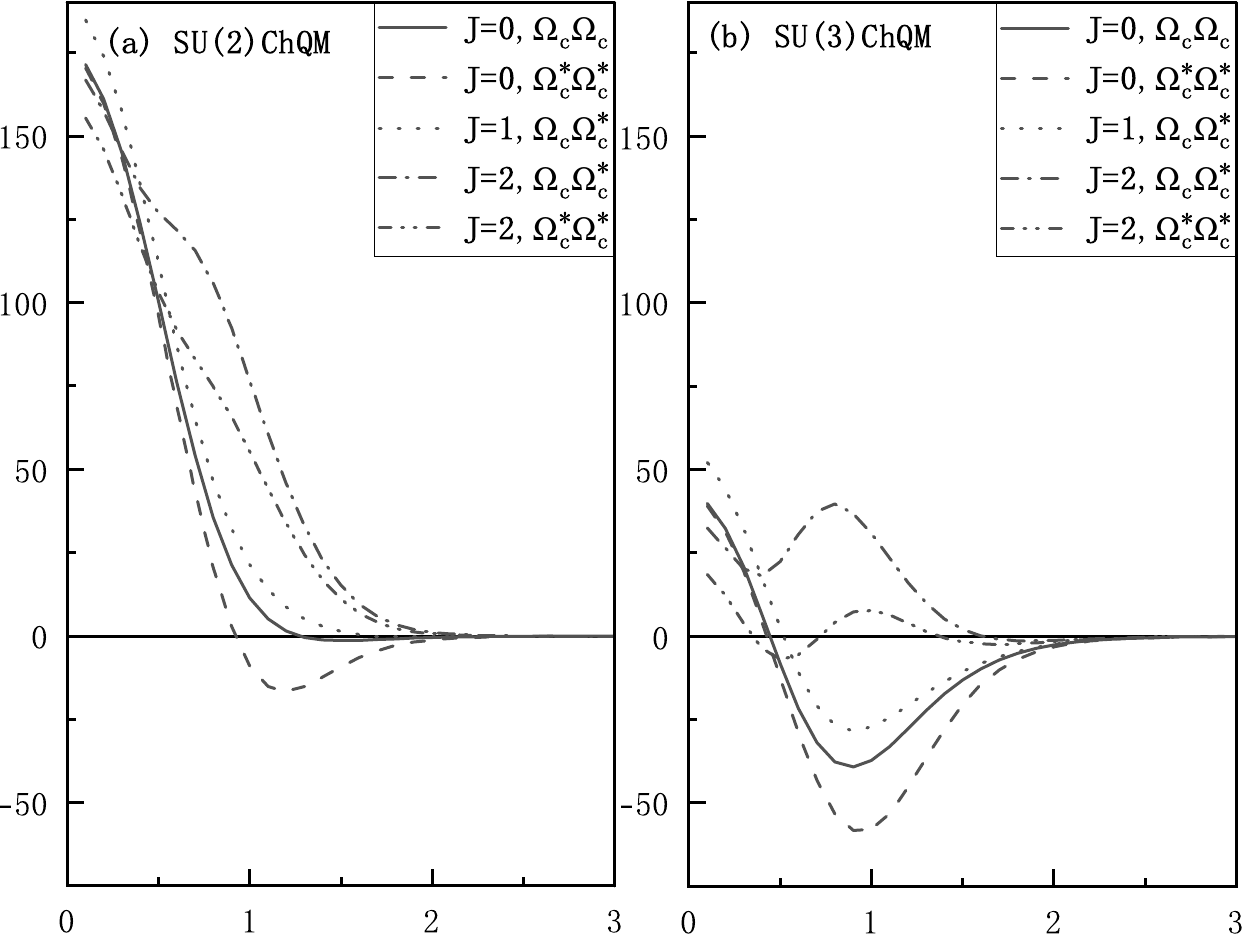}
		\end{minipage}
	\end{subfigure}
	\vspace{0.1cm}
	{\centering $S_i\,(\mathrm{fm})$\par}
	\caption{Effective potentials of the $\Omega_{c}^{(*)}\Omega_{c}^{(*)}$ systems with different $J$.}
	\label{Fig1}
\end{figure}

\begin{figure}[H]
	\centering
	\begin{subfigure}{1.0\linewidth}
		\centering
		\begin{minipage}[c]{0.02\linewidth}
			\centering
			\rotatebox{90}{$V(S_i)\,(\mathrm{MeV})$}
		\end{minipage}
		\hspace{-0.01\linewidth}
		\begin{minipage}[c]{0.96\linewidth}
			\centering
			\includegraphics[width=\linewidth]{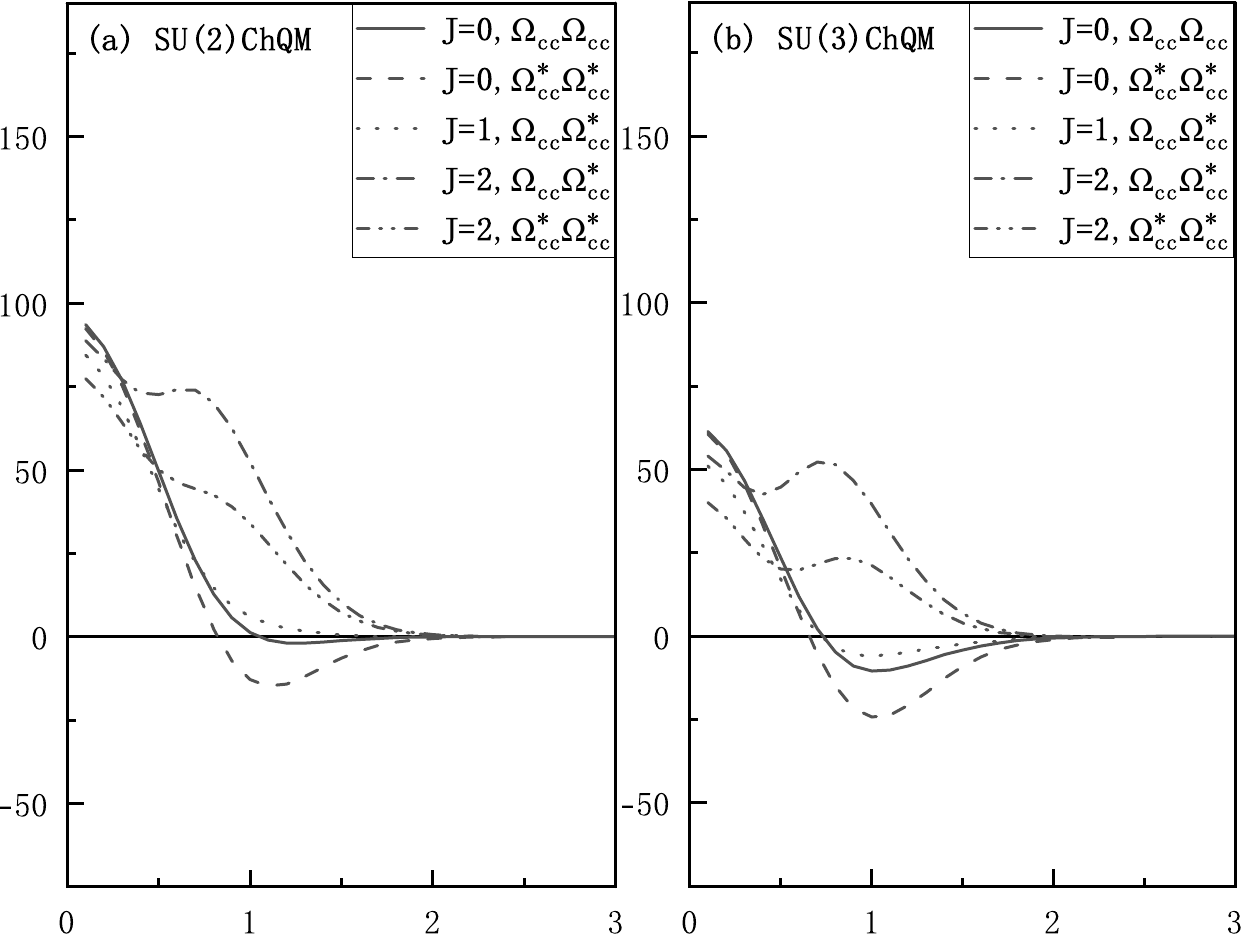}
		\end{minipage}
	\end{subfigure}
	\vspace{0.1cm}
	{\centering $S_i\,(\mathrm{fm})$\par}
	\caption{Effective potentials of the $\Omega_{cc}^{(*)}\Omega_{cc}^{(*)}$ systems with different $J$.}
	\label{Fig2}
\end{figure}

\begin{figure}[H]
	\centering
	\begin{subfigure}{1.0\linewidth}
		\centering
		\begin{minipage}[c]{0.02\linewidth}
			\centering
			\rotatebox{90}{$V(S_i)\,(\mathrm{MeV})$}
		\end{minipage}
		\hspace{-0.01\linewidth}
		\begin{minipage}[c]{0.80\linewidth}
			\centering
			\includegraphics[width=\linewidth]{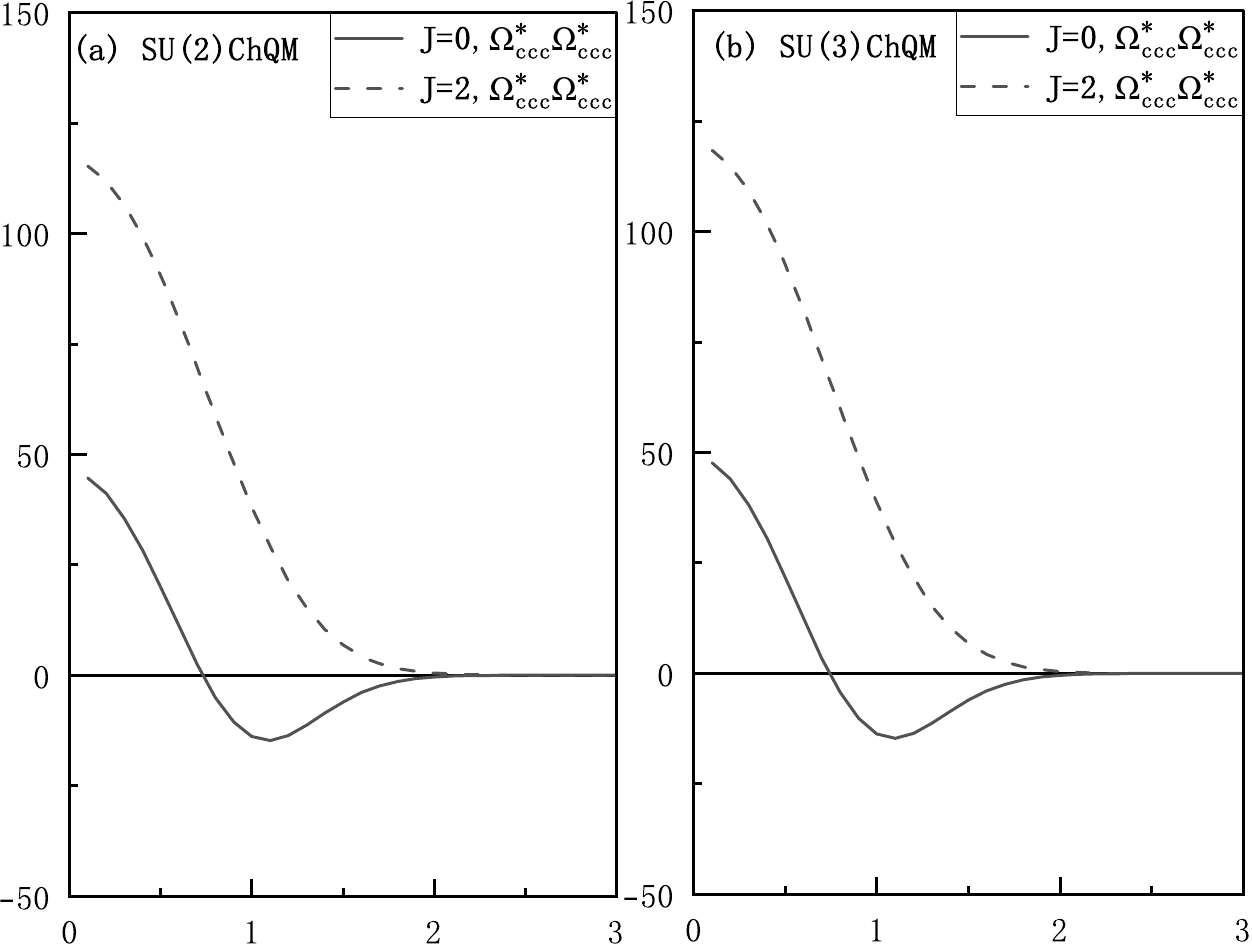}
		\end{minipage}
	\end{subfigure}
	\vspace{0.1cm}
	{\centering $S_i\,(\mathrm{fm})$\par}
	\caption{Effective potentials of the $\Omega_{ccc}^{*}\Omega_{ccc}^{*}$ systems with different $J$.}
	\label{Fig3}
\end{figure}

\begin{figure}[H]
	\centering
	\begin{subfigure}{1.0\linewidth}
		\centering
		\begin{minipage}[c]{0.02\linewidth}
			\centering
			\rotatebox{90}{$V(S_i)\,(\mathrm{MeV})$}
		\end{minipage}
		\hspace{-0.01\linewidth}
		\begin{minipage}[c]{0.80\linewidth}
			\centering
			\includegraphics[width=\linewidth]{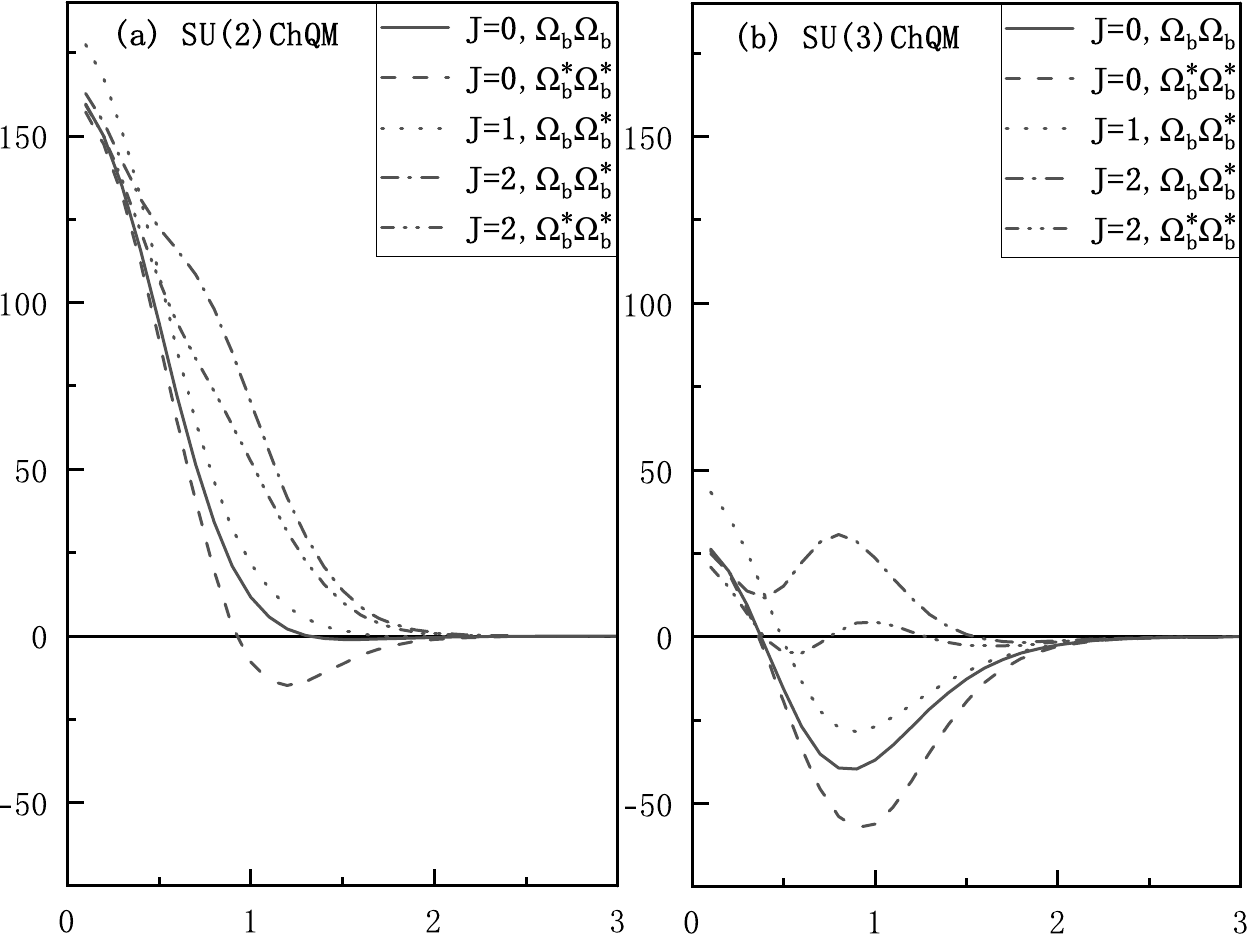}
		\end{minipage}
	\end{subfigure}
	\vspace{0.1cm}
	{\centering $S_i\,(\mathrm{fm})$\par}
	\caption{Effective potentials of the $\Omega_{b}^{(*)}\Omega_{b}^{(*)}$ systems with different $J$ in ChQM.}
	\label{Fig4}
\end{figure}

\begin{figure}[H]
	\centering
	\begin{subfigure}{1.0\linewidth}
		\centering
		\begin{minipage}[c]{0.02\linewidth}
			\centering
			\rotatebox{90}{$V(S_i)\,(\mathrm{MeV})$}
		\end{minipage}
		\hspace{-0.01\linewidth}
		\begin{minipage}[c]{0.80\linewidth}
			\centering
			\includegraphics[width=\linewidth]{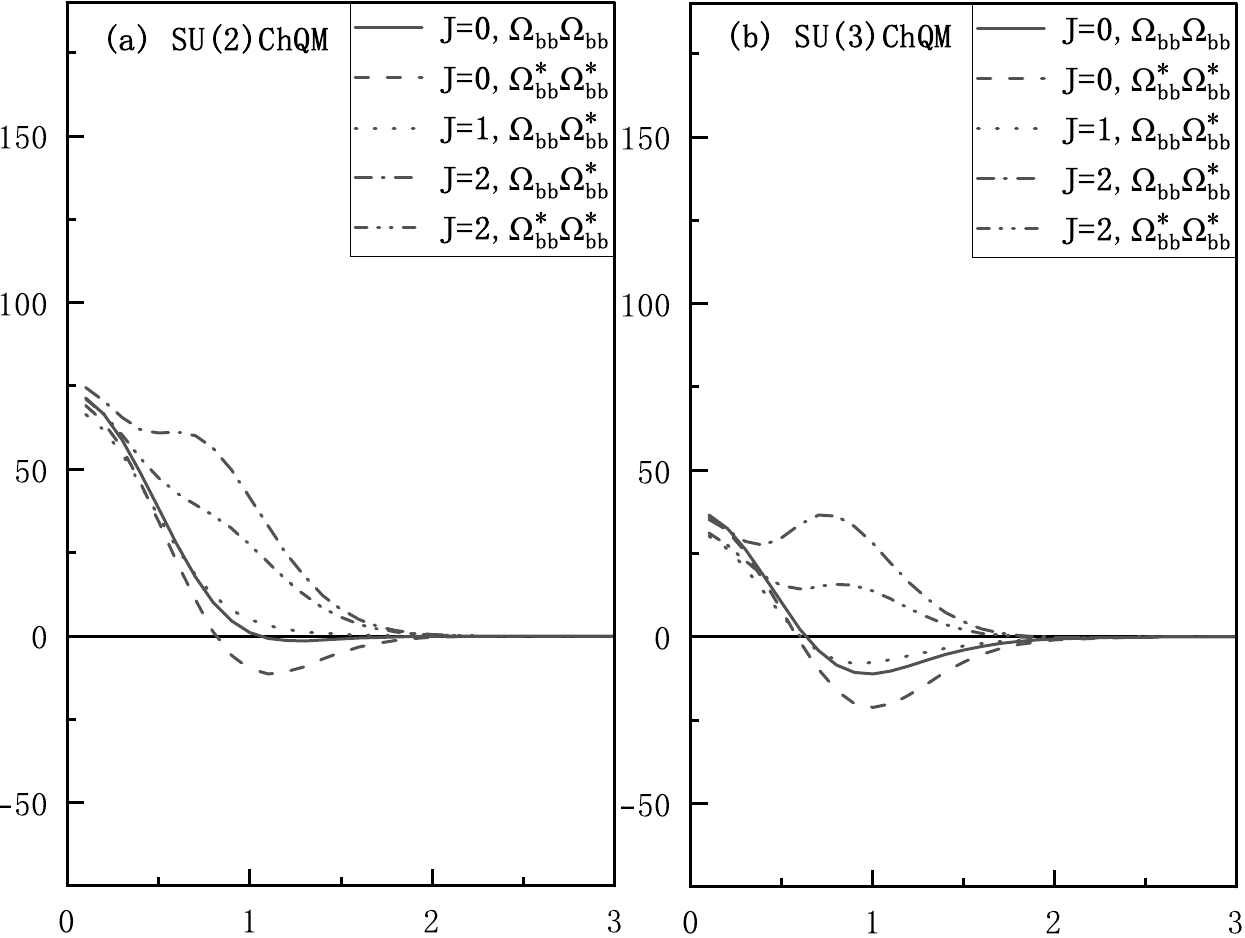}
		\end{minipage}
	\end{subfigure}
	\vspace{0.1cm}
	{\centering $S_i\,(\mathrm{fm})$\par}
	\caption{Effective potentials of the $\Omega_{bb}^{(*)}\Omega_{bb}^{(*)}$ systems with different $J$.}
	\label{Fig5}
\end{figure}

\begin{figure}[H]
	\centering
	\begin{subfigure}{1.0\linewidth}
		\centering
		\begin{minipage}[c]{0.02\linewidth}
			\centering
			\rotatebox{90}{$V(S_i)\,(\mathrm{MeV})$}
		\end{minipage}
		\hspace{-0.01\linewidth}
		\begin{minipage}[c]{0.80\linewidth}
			\centering
			\includegraphics[width=\linewidth]{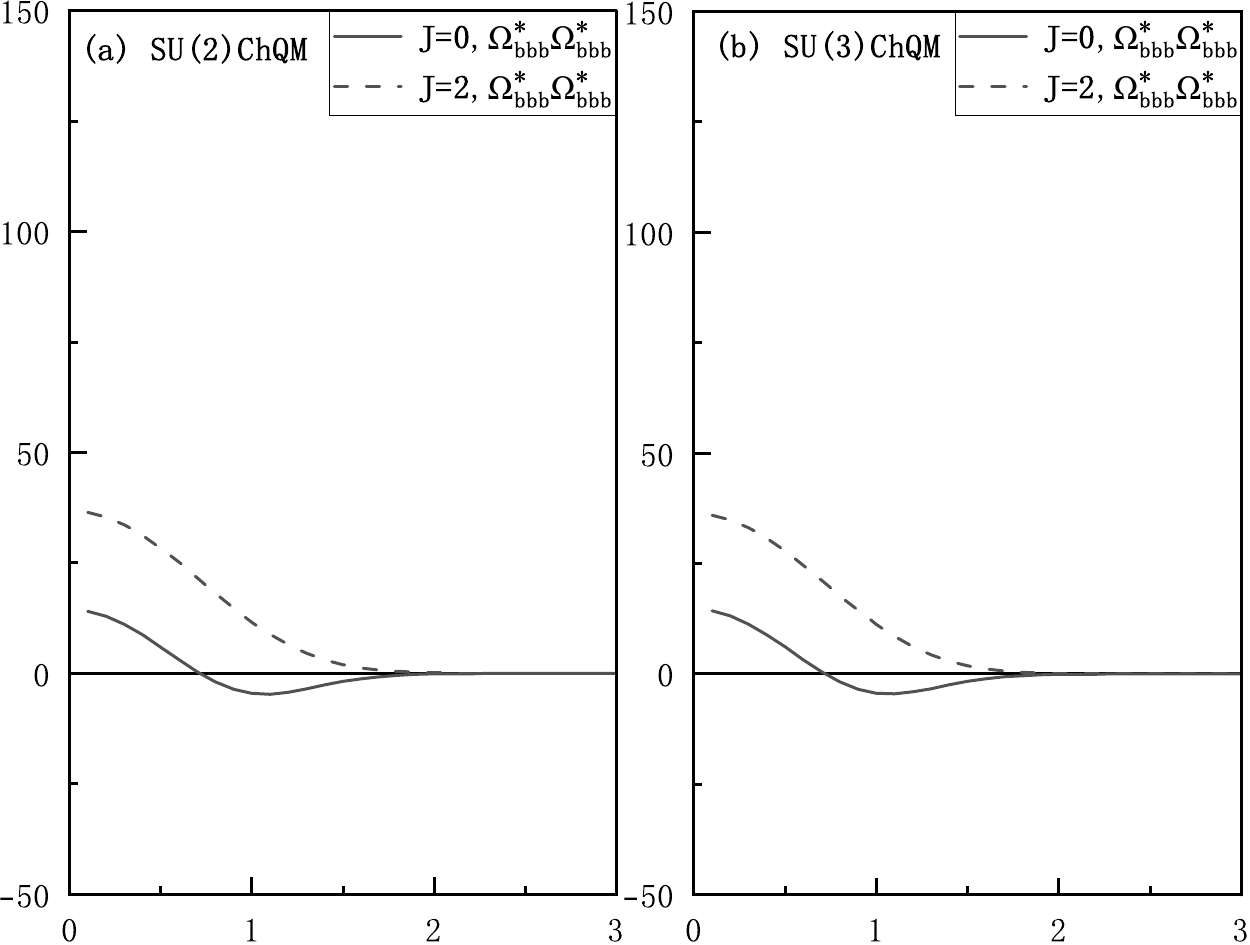}
		\end{minipage}
	\end{subfigure}
	\vspace{0.1cm}
	{\centering $S_i\,(\mathrm{fm})$\par}
	\caption{Effective potentials of the $\Omega_{bbb}^{*}\Omega_{bbb}^{*}$ systems with different $J$.}
	\label{Fig6}
\end{figure}

Since an attractive interaction is essential for the formation of bound states, we investigate the effective potentials of heavy $\Omega\Omega$-like systems.
    The effective potentials are used to study the interaction between two baryons, which is defined as the following form:
	\begin{align}
		V\left(S_i\right)=E\left(S_i\right)-E\left(\infty\right),
	\end{align}
	where $S_i$ denotes the separation distance between the two baryon clusters, and the energy $E\left(S_i\right)$ is explicitly given by:
	\begin{equation}
		E(S_i) = \frac{\langle \Psi_{6q}(S_i) \, | \, H \, | \, \Psi_{6q}(S_i) \rangle}{\langle \Psi_{6q}(S_i) | \Psi_{6q}(S_i) \rangle},
	\end{equation}
	$\Psi_{6q}(S_i)$ is defined as the wave function of a given dibaryon state, with $\langle\Psi_{6q}(S_i)\,|\,H\,|\,\Psi_{6q}(S_i)\rangle$ and $\langle \Psi_{6q}(S_i) | \Psi_{6q}(S_i) \rangle$ being the Hamiltonian matrix element and the norm of the state, respectively. 
	We investigate the dependence of the effective potentials on the total spin $J$ and compare their behaviors in the $SU(2)$ and $SU(3)$ ChQMs.
     The effective potentials of all channels are shown in Figs. \ref{Fig1}-\ref{Fig6}. Although most of these potentials exhibit both attractive and repulsive regions, a negative minimum in the potential between two hadrons indicates an attractive interaction, which may lead to the formation of a bound state.

   
 $\Omega_c^{(*)}\Omega_c^{(*)}$:
    Figure \ref{Fig1} shows the effective potentials of the $\Omega_c^{(*)}\Omega_c^{(*)}$ systems in the $SU(2)$ and $SU(3)$ ChQM frameworks, respectively. 
    For the $SU(2)$ ChQM, as shown in Fig. \ref{Fig1}(a), the interaction of $\Omega_c\Omega_c$ state with $J=0$ system exhibits a very weak attraction, while the $\Omega_c^*\Omega_c^*$ channel shows a slightly stronger but still weak attractive potential. These channels do not exhibit sufficiently strong attraction to support bound states.
    For the $J=1$ and $J=2$, the effective potentials all exhibit purely repulsive potentials. It is nearly impossible to form any bound state. Therefore, the formation of bound states for $\Omega_c^{(*)}\Omega_c^{(*)}$ appears to be disfavored within the \(SU(2)\) ChQM framework.
    A different behavior is observed in the $SU(3)$ ChQM, as can be seen in Fig. \ref{Fig2}(b). For $J=0$, both channels develop pronounced attractive potentials. The attractive potential in the $\Omega_c^*\Omega_c^*$ channel is substantially deeper than that in the $\Omega_c\Omega_c$ channel. The substantially deeper attractive potential in the former channel provides more favorable conditions for binding and may lead to a stronger bound state. For the $J=1$, the effective potential also develops a distinct attractive interaction, which may be sufficiently attractive to support a bound state. In contrast, the $J=2$ systems exhibit weakly attractive or purely repulsive interactions, which are insufficient to support bound states.  

 $\Omega_{cc}^{(*)}\Omega_{cc}^{(*)}$:
 Figure \ref{Fig2} presents the effective potentials of $\Omega_{cc}^{(*)}\Omega_{cc}^{(*)}$ systems in the $SU(2)$ and $SU(3)$ ChQM, respectively. 
    In the $SU(2)$ ChQM, as shown in Fig. \ref{Fig2}(a), the effective potentials exhibit similar features to those of the $\Omega_{c}^{(*)}\Omega_{c}^{(*)}$ systems. 
    For $J=0$, a weak attraction is observed in both the $\Omega_{cc}\Omega_{cc}$ and $\Omega_{cc}^*\Omega_{cc}^*$ channels, with the latter exhibiting a slightly deeper attractive potential.
    For $J=1$ and $J=2$, the effective potentials exhibit purely repulsive behaviors. No sufficiently deep attractive potential appears in $SU(2)$ ChQM.
    For the $SU(3)$ ChQM, as illustrated in Fig. \ref{Fig2}(b), both $J=0$ states exhibit attractive potentials, with the $\Omega_{cc}^*\Omega_{cc}^*$ channel showing more pronounced attraction than the $\Omega_{cc}\Omega_{cc}$ channel. In contrast, the potentials of the $J=1$ and $J=2$ systems remain only very weakly attractive or predominantly repulsive interactions. The formation of bound states is highly unlikely in these channels.
       
       $\Omega_{ccc}^*\Omega_{ccc}^*$:
  Its effective potentials within the $SU(2)$ and $SU(3)$ ChQM frameworks are shown in Fig. \ref{Fig3}. In the $SU(2)$ ChQM, the $J=0$ system exhibits a weakly attractive potential, whereas the $J=2$ system exhibits a purely repulsive potential. The shallow attractive potential well in the $J=0$ system suggests the possibility of forming a weakly bound state, while the repulsive interaction in the $J=2$ system is unfavorable for binding. A similar pattern is observed in the $SU(3)$ ChQM, where the $J=0$ system remains weakly attractive and the $J=2$ system is repulsive. The effective potentials obtained from the two models show no significant differences, since the scalar-meson octet exchange does not contribute to the fully heavy systems. Nevertheless, slight differences remain due to the different model parameters, they do not affect the qualitative conclusions regarding the possible bound-state formation.
    
The effective potentials of bottom-containing $\Omega\Omega$-like systems are presented in Figs.~\ref{Fig4}-\ref{Fig6}. For the same quantum numbers and channel configurations, the bottom-containing systems generally exhibit slightly lower potentials than their charmed partners. Since the overall behaviors are similar, we do not discuss these systems in detail here.

Comparing the results obtained from the two models, we find that the effective potentials are influenced by the total spin $J$ and the meson-exchange interactions included in each model. Within the same model, the attractive interactions generally become weaker as $J$ increases, while the repulsive interactions become more pronounced. 
Furthermore, for a given $J$, the $SU(3)$ ChQM generally produces deeper attractive potentials than the $SU(2)$ ChQM, particularly in the $J=0$ systems. This difference can be mainly attributed to the additional scalar-meson exchange interactions in the $SU(3)$ ChQM, where both the $\sigma$- and $f_0$-meson exchanges contribute additional attraction between $u$, $d$, and $s$ quarks. In contrast, the $\sigma$-meson exchange in the $SU(2)$ ChQM is restricted to the exchange of $u$ and $d$ quarks.
     Consequently, the $SU(3)$ ChQM generally exhibits stronger attractive interactions than the $SU(2)$ ChQM across the $\Omega\Omega$-like systems considered in this work.

The above analysis reveals considerable differences in the effective interactions among the various channels. The effective potential analysis alone is insufficient to determine whether a bound state can be formed, since the binding properties are also governed by the overall dynamics of the system. We therefore perform further dynamical calculations to examine the existence of bound states.

\subsection{Binding energy calculation}

   To investigate the possible existence of bound states, we perform dynamical calculations. We calculated the energies of each single channel. Meanwhile, we also consider the effect of channel coupling and perform coupled channel calculations. The computational results are listed in Tables \ref{tab1}-\ref{tab6}.
   In these tables, $B_{\rm sc}$ defined as $B_{\rm sc}=E_{\rm sc}-E_{\rm th}$, where $E_{\rm sc}$ and $E_{\rm th}$ are the energy obtained from the single-channel calculation and the corresponding theoretical threshold, respectively.
    Similarly, $B_{\rm cc}$ refers to the coupled-channel binding energy, given by $B_{\rm cc}=E_{\rm cc}-E_{\rm th}^{\rm min}$. Here, $E_{\rm cc}$ is the lowest energy obtained from the coupled-channel calculation, and $E_{\rm th}^{\rm min}$ denotes the lowest theoretical threshold among the considered channels. In these tables, superscripts 1 and 2 in $B_{\rm sc}$ and $B_{\rm cc}$ represent the $SU(2)$ and $SU(3)$ ChQMs, respectively.
     The notation “ub” (unbound) indicates that no bound state is obtained.
    
  
   
     \begin{table}[H]
    \centering
    \caption{Binding energies (in MeV) of $\Omega_{c}^{(*)}\Omega_{c}^{(*)}$ channels for different $J$.}
    \label{tab1}
     \renewcommand{\arraystretch}{1.1}
    \begin{tabular}{cccccccccc}
       \hline
        \hline
        ~~$J$ & ~~Channels  & ~~$B^{1}_{\rm sc}$  &~~$B^{2}_{\rm sc}$
         & ~~$B^{1}_{\rm cc}$ & ~~$B^{2}_{\rm cc}$ \\
        \hline

        ~~\multirow{2}{*}{0}
        & ~~$\Omega_c\Omega_c$
         & ~~ub &~~$-8.05 $ 
          & ~~\multirow{2}{*}{ub} 
          &  ~~\multirow{2}{*}{$-18.61$} \\

        & ~~$\Omega_c^*\Omega_c^*$
         & ~~ub & ~~$-20.34$
        & & \\
\hline

        ~~\multirow{1}{*}{1}
       & ~~$\Omega_{c}\Omega_{c}^*$
          & ~~ub &~~$-2.62$ & ~~$...$ &~~$...$\\
\hline
         ~~\multirow{2}{*}{2}
         & ~~$\Omega_{c}\Omega_{c}^*$   
           & ~~ub   & ~~ub
          &   ~~\multirow{2}{*}{ub}
          &   ~~\multirow{2}{*}{ub} \\
          
           & ~~$\Omega^*_{c}\Omega_{c}^*$   
           & ~~ub   & ~~ub \\

        \hline
         \hline
    \end{tabular}
\end{table}
   
    $\Omega_c^{(*)}\Omega_c^{(*)}$:
   Table \ref{tab1} summarizes the binding energies of the $\Omega_c^{(*)}\Omega_c^{(*)}$ systems with different total spins $J$ in the two frameworks.
   For $J=0$, neither the single-channel nor the coupled-channel calculations obtain a bound state in the $SU(2)$ ChQM. This result is in agreement with the effective potentials, as shown in Fig.~\ref{Fig1}(a). The weak attractions in $\Omega_c\Omega_c$ and $\Omega_c^*\Omega_c^*$ channels are insufficient to support a bound state. In contrast, the $SU(3)$ ChQM predicts bound states in both the $\Omega_c\Omega_c$ and $\Omega_c^*\Omega_c^*$ channels, with binding energies of $-8.05$ and $-20.34$ MeV, respectively. The deeper attractive potential of the latter, as shown in Fig. \ref{Fig1}(b), is also reflected in its stronger binding. When channel coupling is included, the binding energy is $-18.61$ MeV, indicating the formation of a bound state below the lowest threshold in this coupled-channel calculation.
   For the $J=1$, the $\Omega_c\Omega_c^*$ channel remains unbound in the $SU(2)$ ChQM, whereas the $SU(3)$ ChQM gives a shallow bound state with a binding energy of $-2.62$ MeV. The enhanced attraction in the $SU(3)$ ChQM may be primarily associated with the additional scalar-meson exchange interactions. For the $J=2$, neither model produces a bound state in the single-channel and channel-coupling calculations. The interactions of $J=2$, as shown in Figs. \ref{Fig1}(a) and \ref{Fig1}(b), are predominantly repulsive or only weakly attractive, making them insufficient to support bound states.


\begin{table}[H]
    \centering
    \caption{Binding energies (in MeV) of $\Omega_{cc}^{(*)}\Omega_{cc}^{(*)}$ channels for different $J$.}
    \label{tab2}
     \renewcommand{\arraystretch}{1.1}
    \begin{tabular}{ccccccc}
       \hline
        \hline
        ~~$J$ & ~~Channels  & ~~$B^{1}_{\rm sc}$  &~~$B^{2}_{\rm sc}$
         & ~~$B^{1}_{\rm cc}$ & ~~$B^{2}_{\rm cc}$  \\
        \hline

        ~~\multirow{2}{*}{0}
        & ~~$\Omega_{cc}\Omega_{cc}$
            & ~~ub     & ~~ub
        &~~\multirow{2}{*}{ub} 
         &~~\multirow{2}{*}{ub}  \\

        & ~~$\Omega_{cc}^*\Omega_{cc}^*$
          & ~~ub    & ~~$-2.36$    &  \\
\hline

        ~~\multirow{1}{*}{1}
        & ~~$\Omega_{cc}\Omega_{cc}^*$
        & ~~ub &~~ub &~~$...$ &~~$...$ \\
\hline
 ~~\multirow{2}{*}{2}
        & ~~$\Omega_{cc}\Omega_{cc}^*$
          &~~ub &~~ub
          & ~~\multirow{2}{*}{ub}
           & ~~\multirow{2}{*}{ub} \\

        & ~~$\Omega_{cc}^*\Omega_{cc}^*$
         &~~ub   &~~ub    & \\

        \hline
         \hline
    \end{tabular}
\end{table}


 $\Omega_{cc}^{(*)}\Omega_{cc}^{(*)}$:
The calculated result of the $\Omega_{cc}^{(*)}\Omega_{cc}^{(*)}$ systems is summarized in Table \ref{tab2}. We now discuss the binding properties of the $\Omega_{cc}^{(*)}\Omega_{cc}^{(*)}$ systems.
 For $J=0$, no bound states are obtained in the $SU(2)$ ChQM, while the $SU(3)$ ChQM predicts a shallow bound state in the $\Omega_{cc}^*\Omega_{cc}^*$ channel, with a binding energy of $-2.36$ MeV. However, the coupled-channel calculation does not produce an energy below the lowest theoretical threshold. This indicates that the $J=0$ systems does not persist as a bound state when the channels are coupled. For the $J=1$ and $J=2$, all the considered channels remain unbound in both models, consistent with the relatively weak attraction or predominantly repulsive interactions observed in the effective potential analysis, which are shown in Figs. \ref{Fig2}(a) and \ref{Fig2}(b).

\begin{table}[H]
    \centering
    \caption{Binding energies (in MeV) of $\Omega_{ccc}^*\Omega_{ccc}^{*}$ channels for different $J$.}
    \label{tab3}
     \renewcommand{\arraystretch}{1.1}
    \begin{tabular}{ccccccc}
       \hline
        \hline
        ~~$J$ & ~~Channels  & ~~$B^{1}_{\rm sc}$  &~~$B^{2}_{\rm sc}$
         & ~~$B^{1}_{\rm cc}$ & ~~$B^{2}_{\rm cc}$\\
        \hline

        ~~\multirow{1}{*}{0}
        & ~~$\Omega_{ccc}^*\Omega_{ccc}^*$
        & ~~$-1.24 $  & ~~$-0.94$ &~~$...$&~~$...$ \\

        ~~\multirow{1}{*}{2}
        & ~~$\Omega_{ccc}^*\Omega_{ccc}^*$
           & ~~ub &~~ub &~~$...$&~~$...$ \\
        
        \hline
         \hline
    \end{tabular}
\end{table}

$\Omega_{ccc}^*\Omega_{ccc}^*$:
 We examine the binding properties of the fully heavy $\Omega_{ccc}^*\Omega_{ccc}^*$ systems, with the calculated results summarized in Table \ref{tab3}. For $J=0$, both systems exhibit shallow binding in the two ChQM frameworks. Specifically, the binding energies of the $\Omega_{ccc}^*\Omega_{ccc}^*$ system are $-1.24$ and $-0.94$ MeV in the $SU(2)$ and $SU(3)$ ChQM, respectively. Although the effective potentials exhibit only weak attraction, these interactions may still support very shallow bound states in present calculations. 
 
  The binding-energy results for the bottom-containing systems are presented in Tables~\ref{tab4}--\ref{tab6}. Most of these systems exhibit binding behaviors similar to their charmed partners, except for the $J=0$ $\Omega_{bb}^{(*)}\Omega_{bb}^{(*)}$ systems. In the $SU(3)$ ChQM, shallow bound states are found in both the $\Omega_{bb}\Omega_{bb}$ and $\Omega_{bb}^*\Omega_{bb}^*$ channels, with binding energies of $-0.04$ and $-3.66$ MeV, respectively. When channel coupling is included, the binding energy increases in magnitude to $-4.35$ MeV, suggesting that channel coupling further enhances the binding.
  In general, the bottom-containing systems exhibit slightly larger binding energies in magnitude than their charmed partners. For example, for $J=0$, the binding energy of the $\Omega_b^{(*)}\Omega_b^{(*)}$ channels are $-27.90$ MeV, compared with $-18.61$ MeV for the corresponding $\Omega_c^{(*)}\Omega_c^{(*)}$ channels. The stronger binding in the bottom-containing systems may be attributed to the suppression of kinetic energy due to their larger reduced masses, which favors bound-state formation.


 \begin{table}[H]
    \centering
    \caption{Binding energies (in MeV) of $\Omega_{b}^{(*)}\Omega_{b}^{(*)}$ channels for different $J$.}
    \label{tab4}
     \renewcommand{\arraystretch}{1.1}
    \begin{tabular}{ccccccccc}
        \hline
         \hline
        ~~$J$ & ~~Channels  & ~~$B^{1}_{\rm sc}$  &~~$B^{2}_{\rm sc}$
         & ~~$B^{1}_{\rm cc}$ & ~~$B^{2}_{\rm cc}$ \\
      \hline

        ~~\multirow{2}{*}{0}
        & ~~$\Omega_b\Omega_b$
         & ~~ub &~~$-10.40$        
        &~~\multirow{2}{*}{ub}  &~~\multirow{2}{*}{$-27.90$}\\

        & ~~$\Omega_b^*\Omega_b^*$
         & ~~ub & ~~$-22.18$
        & & \\
\hline

        ~~\multirow{1}{*}{1}
        & ~~$\Omega_b\Omega_b^*$
        & ~~ub &~~$-3.88$ &~~$...$ &~~$...$ \\
        \hline
        ~~\multirow{2}{*}{2}
        & ~~$\Omega_b\Omega_b^*$
         & ~~ub &~~ub 
        & ~~\multirow{2}{*}{ub} 
        & ~~\multirow{2}{*}{ub} \\

        & ~~$\Omega_b^*\Omega_b^*$
        & ~~ub &~~ub 
         \\

        \hline
         \hline
    \end{tabular}
\end{table}

\begin{table}[H]
    \centering
    \caption{Binding energies (in MeV) of $\Omega_{bb}^{(*)}\Omega_{bb}^{(*)}$ channels for different $J$.}
    \label{tab5}
     \renewcommand{\arraystretch}{1.1}
    \begin{tabular}{ccccccc}
        \hline
         \hline
        ~~$J$ & ~~Channels & ~~$B^{1}_{\rm sc}$  &~~$B^{2}_{\rm sc}$
         & ~~$B^{1}_{\rm cc}$ & ~~$B^{2}_{\rm cc}$ \\
        \hline

        ~~\multirow{2}{*}{0}
        & ~~$\Omega_{bb}\Omega_{bb}$
          & ~~ub &~~$-0.04$ 
        & ~~\multirow{2}{*}{ub} 
         & ~~\multirow{2}{*}{$-4.35$} \\

        & ~~$\Omega_{bb}^*\Omega_{bb}^*$
      &~~ub &~~$-3.66 $
        & & \\
\hline

        ~~\multirow{1}{*}{1}
        & ~~$\Omega_{bb}\Omega_{bb}^*$
       & ~~ub & ~~ub &~~$...$ &~~$...$ \\
       \hline
         ~~\multirow{2}{*}{2}
       &~~$\Omega_{bb}\Omega_{bb}^*$
         &~~ub     &~~ub
        &~~\multirow{2}{*}{ub}
        &~~\multirow{2}{*}{ub} \\
        
         &~~$\Omega_{bb}^*\Omega_{bb}^*$
         &~~ub  &~~ub
        & & \\

       \hline
        \hline
    \end{tabular}
\end{table}

\begin{table}[H]
    \centering
    \caption{Binding energies (in MeV) of $\Omega_{bbb}^*\Omega_{bbb}^{*}$ channels for different $J$.}
    \label{tab6}
     \renewcommand{\arraystretch}{1.1}
    \begin{tabular}{ccccccc}
        \hline
         \hline
        ~~$J$ & ~~Channels  & ~~$B^{1}_{\rm sc}$  &~~$B^{2}_{\rm sc}$
         & ~~$B^{1}_{\rm cc}$ & ~~$B^{2}_{\rm cc}$ \\
        \hline

        ~~\multirow{1}{*}{0}
        & ~~$\Omega_{bbb}^*\Omega_{bbb}^*$
          & ~~$-0.28$ &~~$ -0.19$ &~~$...$&~~$...$ \\

        ~~\multirow{1}{*}{2}
        & ~~$\Omega_{bbb}^*\Omega_{bbb}^*$
          & ~~ub &~~ub &~~$...$&~~$...$ \\
        
        \hline
         \hline
    \end{tabular}
\end{table}

Overall, the calculated results indicate that the $SU(3)$ ChQM generally favors bound-state formation compared with the $SU(2)$ ChQM, particularly in $J=0$ $\Omega\Omega$-like systems containing heavy quarks. This tendency is consistent with the stronger attractive interactions observed in the effective potential analysis, which are mainly associated with the additional scalar-meson exchanges in the $SU(3)$ ChQM. 
   
   We further compare our results with previous theoretical studies of $\Omega_{Q}^{(*)}\Omega_{Q}^{(*)}$ systems. The study based on the OBE model has reported possible bound states in the two charmed baryons. Lee $et~al$. investigated the $\Omega_c\Omega_c$ system and predicted a $J=0$ bound state, with the binding energy ranging from 1.07 to 19.88 MeV as the cutoff parameter increases from 0.96 to 1.70 GeV \cite{nlz}. 
   In our calculations, the $SU(3)$ ChQM predicts a bound state in the coupled $J=0$ $ \Omega_c^{(*)}\Omega_c^{(*)}$ system, with a binding energy of $-18.61$ MeV, which is consistent with the result of Ref. \cite{nlz}.
   In contrast, Qi $et~al$. investigated heavy dibaryon systems using the Bethe-Salpeter equation and found no bound states in the $\Omega_Q\Omega_Q$ systems ($Q=c,b$) \cite{jjq}.

For the $\Omega_{QQ}^{(*)}\Omega_{QQ}^{(*)}$ systems, Junnarkar and Mathur investigated the spin-zero $\Omega_{cc}\Omega_{cc}$ and $\Omega_{bb}\Omega_{bb}$ dibaryons using lattice QCD \cite{pmj}. Their continuum-extrapolated energy differences relative to the corresponding thresholds are $6(17)$ and $-38(40)$ MeV, respectively. However, the relatively large uncertainties prevent a definitive conclusion regarding the existence of bound states in these channels. 
In our calculations, neither the charm-containing nor the bottom-containing $J=0$ channels support bound states in the $SU(2)$ ChQM. In the $SU(3)$ ChQM, the $\Omega_{cc}\Omega_{cc}$ channel remains unbound, while the $\Omega_{cc}^*\Omega_{cc}^*$ channel supports a shallow bound state with the binding energy of $-2.36$ MeV. By contrast, both the $\Omega_{bb}\Omega_{bb}$ and $\Omega_{bb}^*\Omega_{bb}^*$ channels exhibit weak binding, with binding energies of $-0.04$ and $-3.66$ MeV, respectively.


For the fully heavy $\Omega_{ccc}^*\Omega_{ccc}^*$ and $\Omega_{bbb}^*\Omega_{bbb}^*$ systems, lattice QCD studies have reported relatively deeply bound states. Dhindsa $et~al$. reported a clear signal of a bound state in the spin-singlet $\Omega_{ccc}\Omega_{ccc}$ system, with an energy shift of $-45(24)$ MeV relative to the corresponding two-baryon threshold~\cite{nsd}. Similarly, Mathur $et~al$. found strong evidence for a deeply bound $\Omega_{bbb}\Omega_{bbb}$ state in the $^1S_0$ channel, with a binding energy of $-81^{+14}_{-16}$ MeV~\cite{nm}. In contrast, QDCSM calculation predicted much shallower $J^P=0^+$ bound states, with single-channel binding energies of $-2.5$ and $-0.9$ MeV for the $\Omega_{ccc}^*\Omega_{ccc}^*$ and $\Omega_{bbb}^*\Omega_{bbb}^*$ systems, respectively~\cite{full}. In this work, the ChQM calculations also predict shallow bound states in the $\Omega_{ccc}^*\Omega_{ccc}^*$ and $\Omega_{bbb}^*\Omega_{bbb}^*$ systems, close to the corresponding QDCSM predictions.


Taken together, these studies reveal that different theoretical approaches can lead to different predictions for the binding properties of heavy $\Omega\Omega$-like systems, highlighting the importance of the underlying baryon-baryon interactions in determining the existence of these states. Further investigations are therefore needed to understand the binding mechanisms of heavy flavored $\Omega\Omega$ systems.

\subsection{The low-energy scattering phase shifts}

  To examine these bound states and assess the consistency of the binding-energy predictions, we further investigate the low-energy scattering properties of these systems by examining the behavior of the scattering phase shifts and extracting the scattering lengths and effective ranges. In addition, we calculate the distance of two baryons to achieve the spatial configurations of the predicted bound states.
  
\begin{figure}[H]
	\centering
	\begin{subfigure}{1.0\linewidth}
		\centering
		\begin{minipage}[c]{0.02\linewidth}
			\centering
			\rotatebox{90}{\scriptsize{Phase Shifts(deg.)}}
		\end{minipage}
		\hspace{-0.01\linewidth}
		\begin{minipage}[c]{0.80\linewidth}
			\centering
			\includegraphics[width=\linewidth]{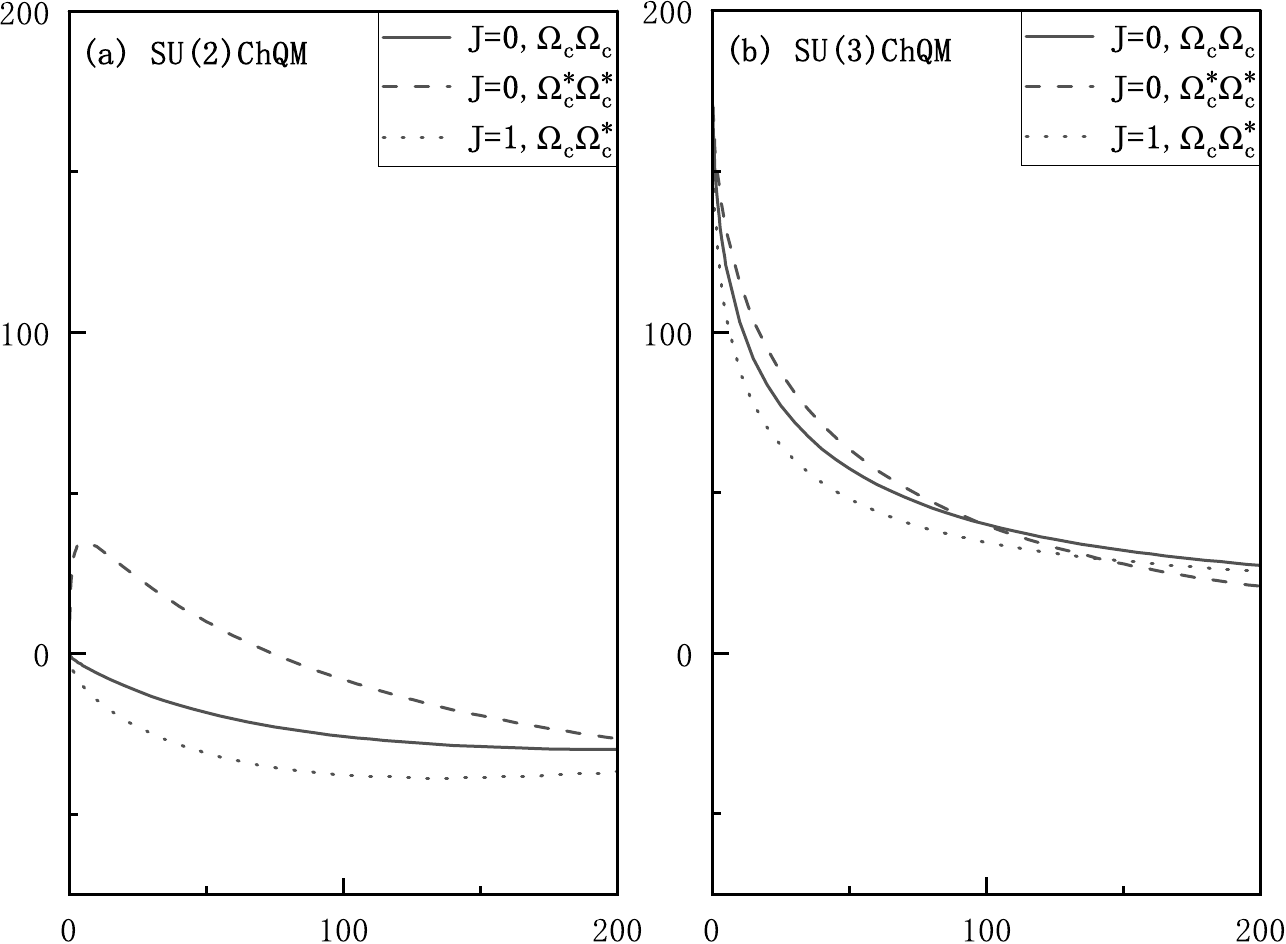}
		\end{minipage}
	\end{subfigure}
	\vspace{0.1cm}
	{\centering $ \mathrm{E_{c.m.}\left(MeV\right)} \quad \text{}$}
	\caption{Phase shifts of the $\Omega_{c}^{(*)}\Omega_{c}^{(*)}$ systems with different $J$.}
	\label{Fig7}
\end{figure}

\begin{figure}[H]
	\centering
	\begin{subfigure}{1.0\linewidth}
		\centering
		\begin{minipage}[c]{0.02\linewidth}
			\centering
			\rotatebox{90}{\scriptsize{Phase Shifts(deg.)}}
		\end{minipage}
		\hspace{-0.01\linewidth}
		\begin{minipage}[c]{0.80\linewidth}
			\centering
			\includegraphics[width=\linewidth]{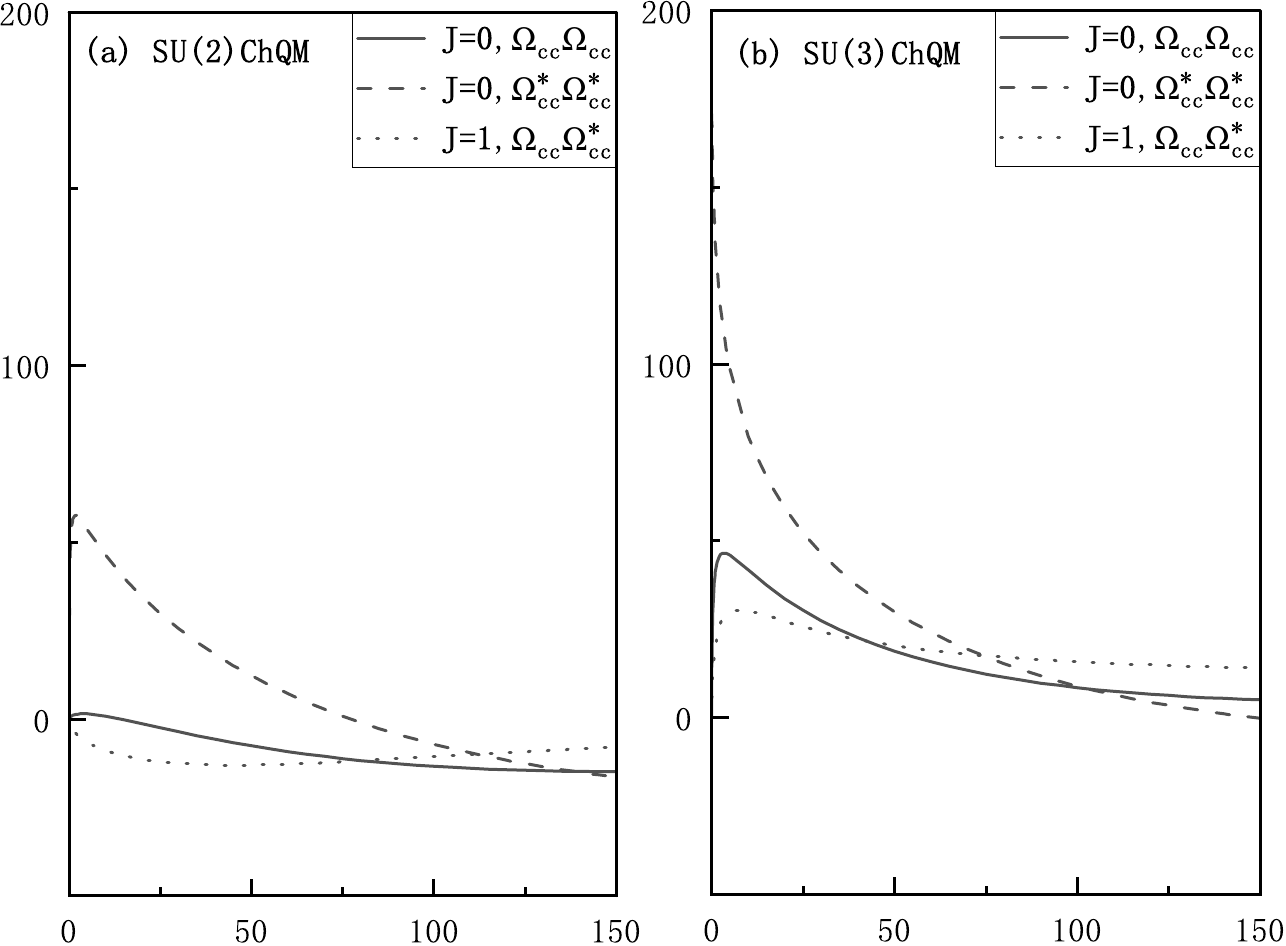}
		\end{minipage}
	\end{subfigure}
	\vspace{0.1cm}
	{\centering $ \mathrm{E_{c.m.}\left(MeV\right)} \quad \text{}$}
	\caption{Phase shifts of the $\Omega_{cc}^{(*)}\Omega_{cc}^{(*)}$ systems with different $J$.}
	\label{Fig8}
\end{figure}

\begin{figure}[H]
	\centering
	\begin{subfigure}{1.0\linewidth}
		\centering
		\begin{minipage}[c]{0.02\linewidth}
			\centering
			\rotatebox{90}{\scriptsize{Phase Shifts(deg.)}}
		\end{minipage}
		\hspace{-0.01\linewidth}
		\begin{minipage}[c]{0.80\linewidth}
			\centering
			\includegraphics[width=\linewidth]{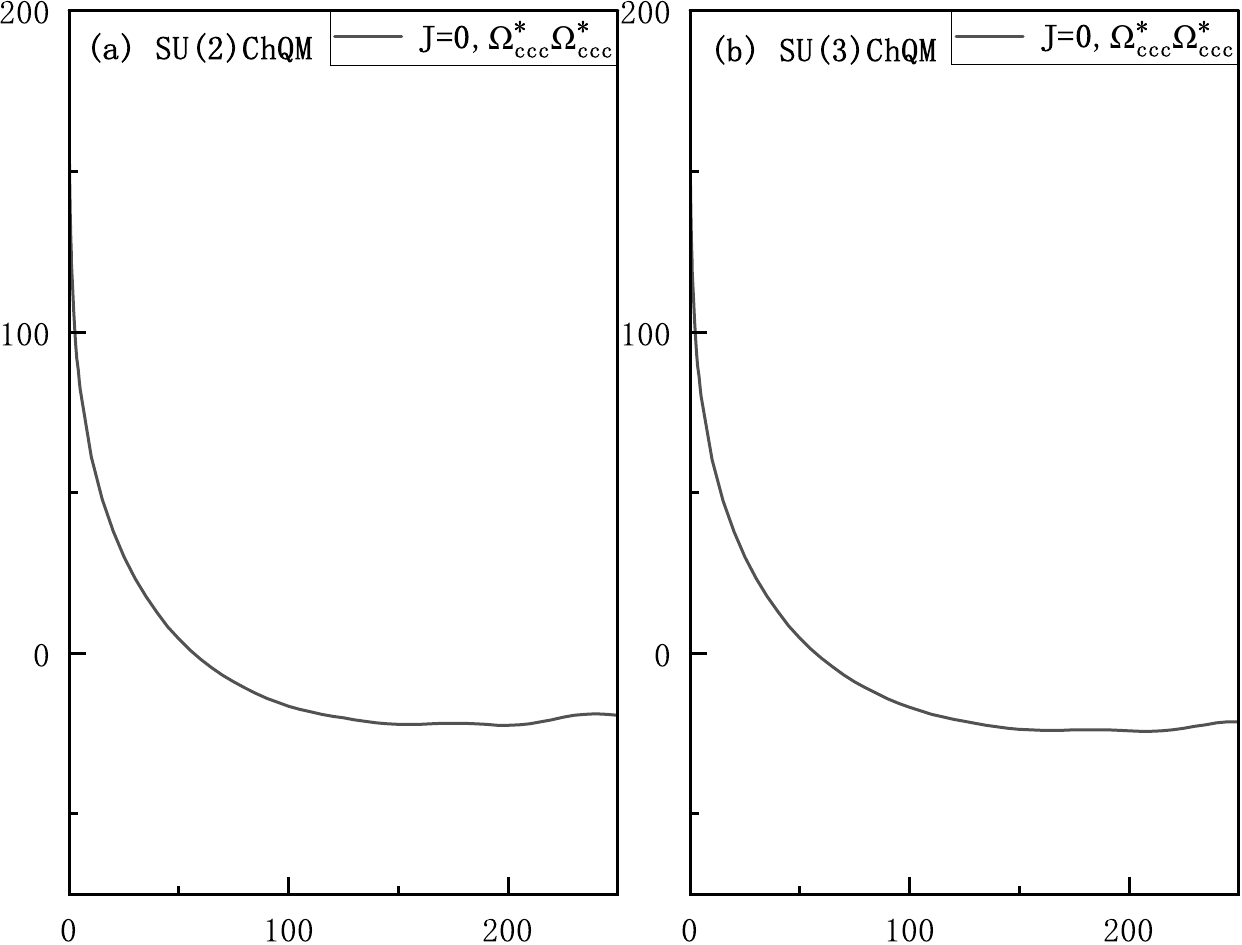}
		\end{minipage}
	\end{subfigure}
	\vspace{0.1cm}
	{\centering $ \mathrm{E_{c.m.}\left(MeV\right)} \quad \text{}$}
	\caption{Phase shifts of the $\Omega_{ccc}^{(*)}\Omega_{ccc}^{(*)}$ systems with different $J$.}
	\label{Fig9}
\end{figure}

\begin{figure}[H]
	\centering
	\begin{subfigure}{1.0\linewidth}
		\centering
		\begin{minipage}[c]{0.02\linewidth}
			\centering
			\rotatebox{90}{\scriptsize{Phase Shifts(deg.)}}
		\end{minipage}
		\hspace{-0.01\linewidth}
		\begin{minipage}[c]{0.80\linewidth}
			\centering
			\includegraphics[width=\linewidth]{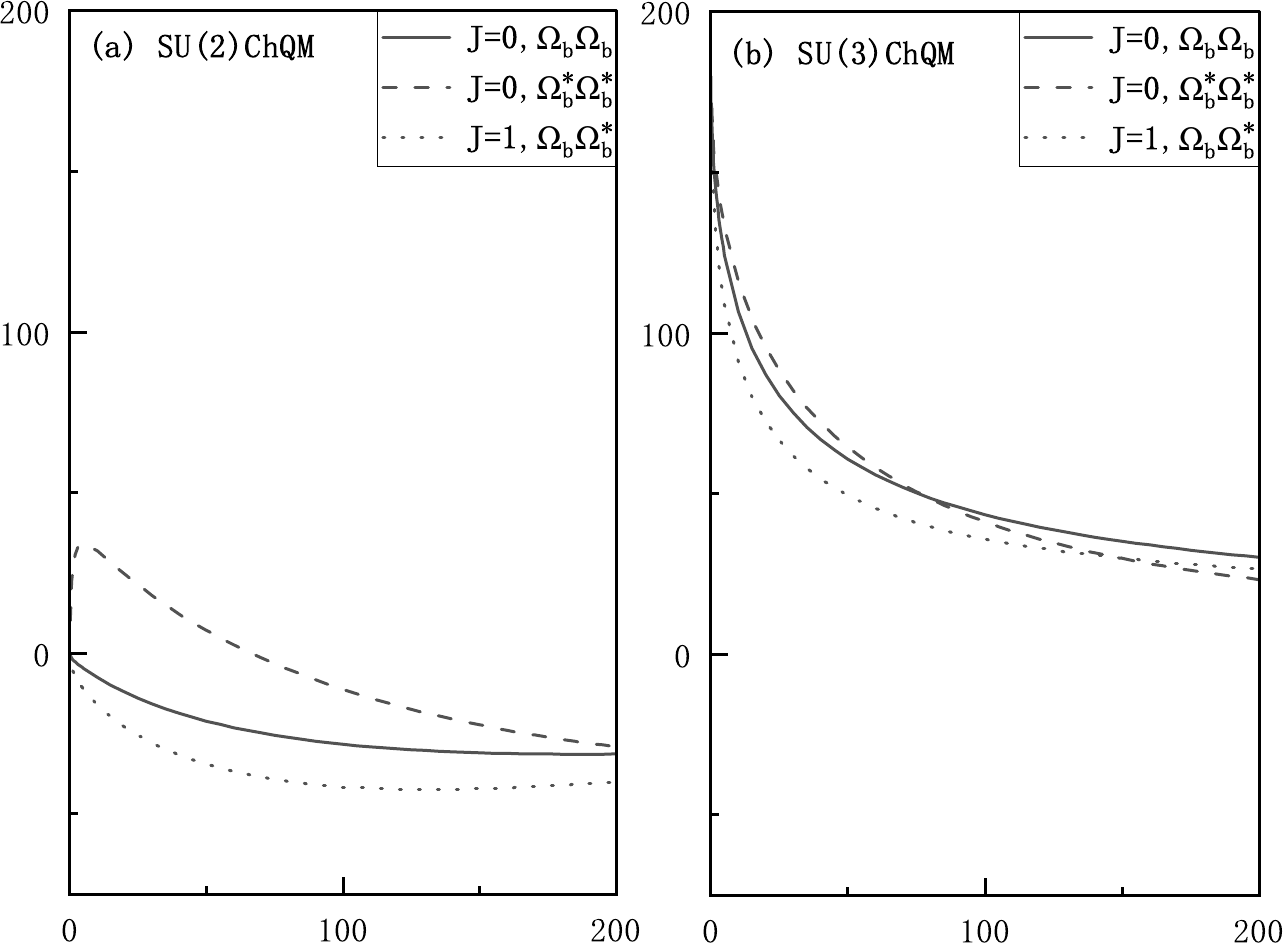}
		\end{minipage}
	\end{subfigure}
	\vspace{0.1cm}
	{\centering $ \mathrm{E_{c.m.}\left(MeV\right)} \quad \text{}$}
	\caption{Phase shifts of the $\Omega_{b}^{(*)}\Omega_{b}^{(*)}$ systems with different $J$.}
	\label{Fig10}
\end{figure}

\begin{figure}[H]
	\centering
	\begin{subfigure}{1.0\linewidth}
		\centering
		\begin{minipage}[c]{0.02\linewidth}
			\centering
			\rotatebox{90}{\scriptsize{Phase Shifts(deg.)}}
		\end{minipage}
		\hspace{-0.01\linewidth}
		\begin{minipage}[c]{0.80\linewidth}
			\centering
			\includegraphics[width=\linewidth]{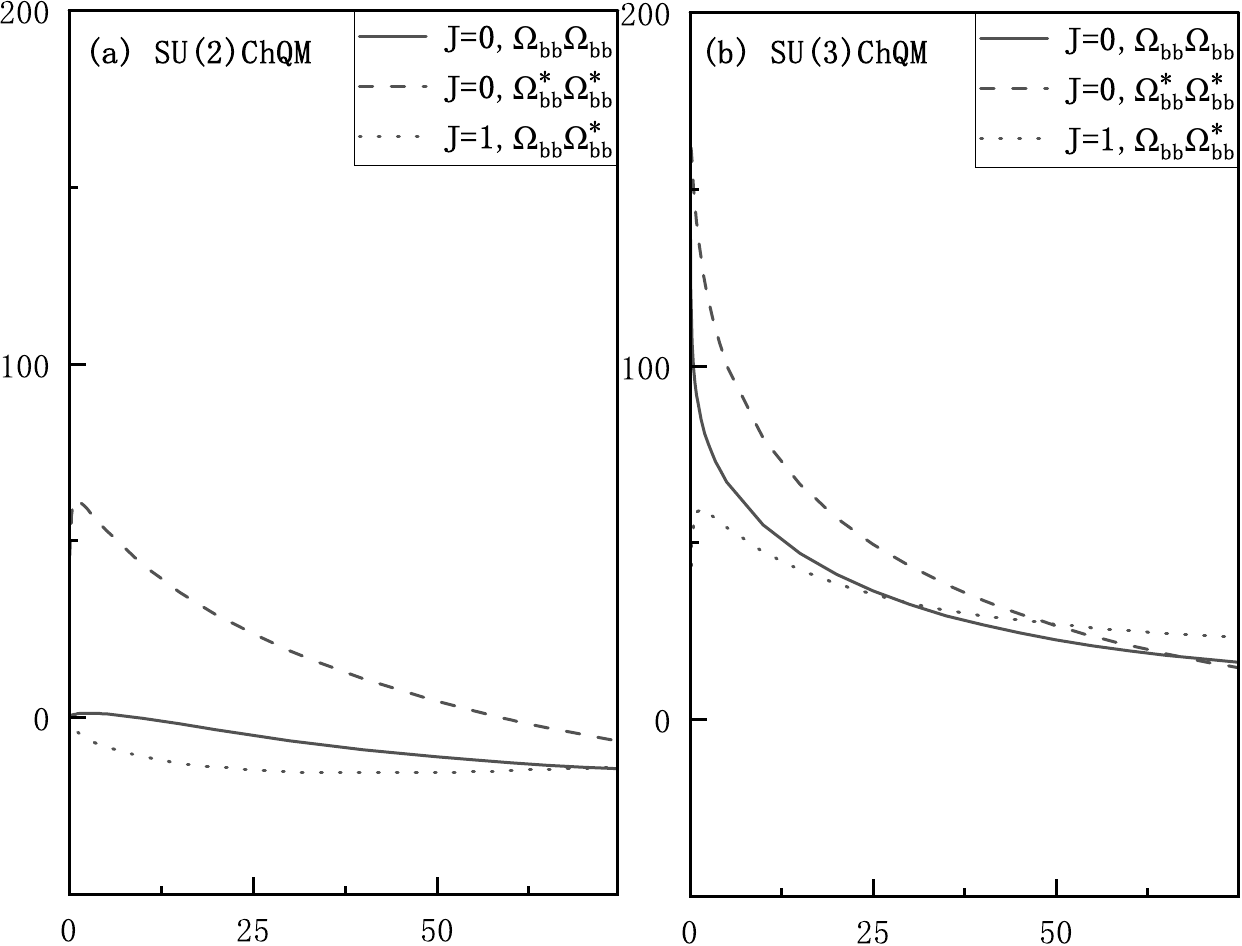}
		\end{minipage}
	\end{subfigure}
	\vspace{0.1cm}
{\centering $ \mathrm{E_{c.m.}\left(MeV\right)} \quad \text{}$}
	\caption{Phase shifts of the $\Omega_{bb}^{*}\Omega_{bb}^{*}$ systems with different $J$.}
	\label{Fig11}
\end{figure}

\begin{figure}[H]
	\centering
	\begin{subfigure}{1.0\linewidth}
		\centering
		\begin{minipage}[c]{0.02\linewidth}
			\centering
			\rotatebox{90}{\scriptsize{Phase Shifts(deg.)}}
		\end{minipage}
		\hspace{-0.01\linewidth}
		\begin{minipage}[c]{0.80\linewidth}
			\centering
			\includegraphics[width=\linewidth]{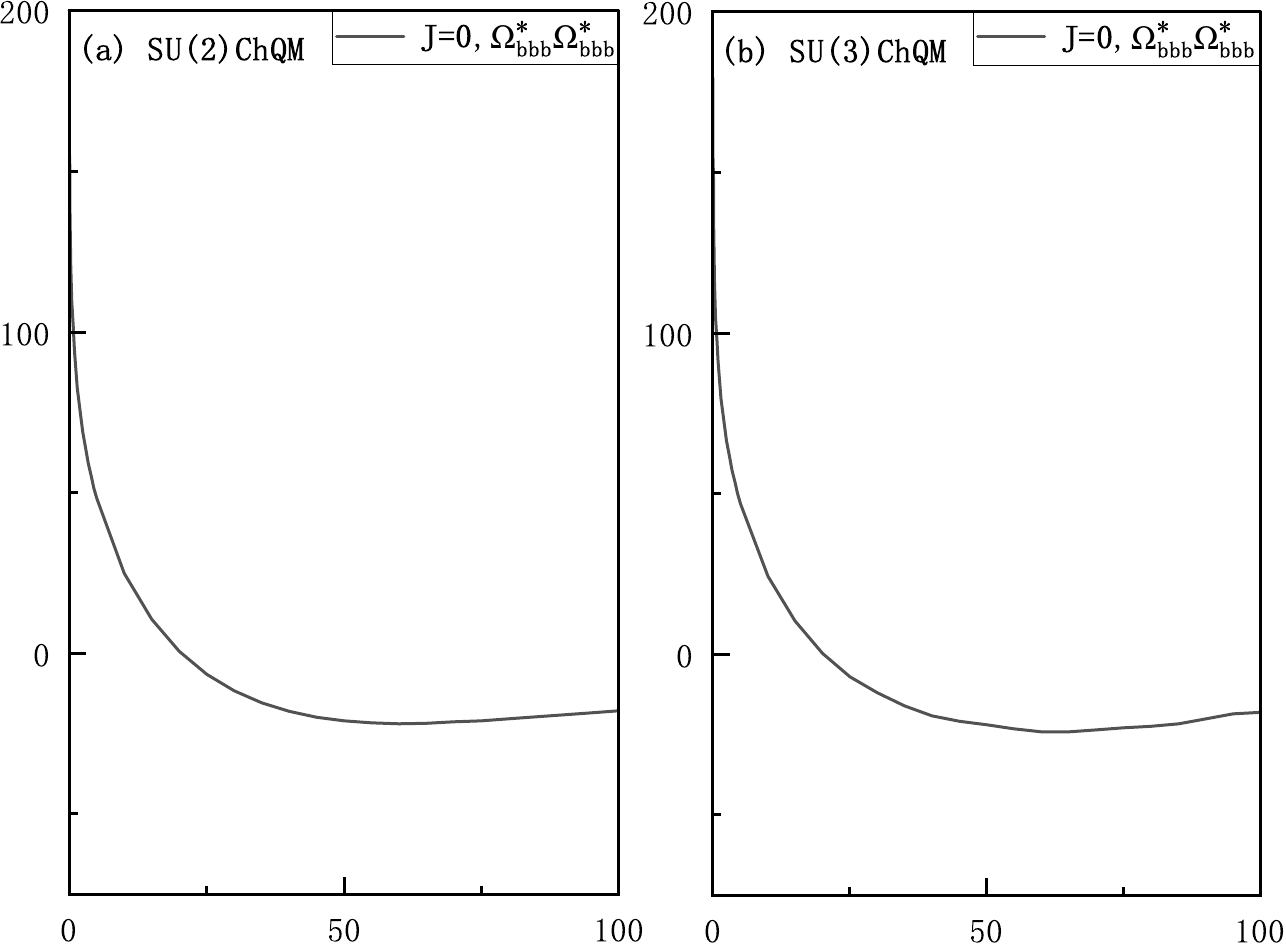}
		\end{minipage}
	\end{subfigure}
	\vspace{0.1cm}
	{\centering $ \mathrm{E_{c.m.}\left(MeV\right)} \quad \text{}$}
	\caption{Phase shifts of the $\Omega_{bbb}^{*}\Omega_{bbb}^{*}$ systems with different $J$.}
	\label{Fig12}
\end{figure}

  The scattering phase shifts are calculated using the Kohn–Hulthén–Kato (KHK) variational method, with further details provided in Ref.~\cite{khk}. Since no bound states are found in the $J=2$, we only focus on the $J=0$ and $J=1$ systems, with the corresponding phase shifts shown in Figs.~\ref{Fig7}--\ref{Fig12}.
When the scattering phase shifts approach $180^\circ$ as $E_{\rm c.m.}\to 0$ and decrease rapidly with increasing energy, this behavior may suggest the existence of a bound state. In contrast, a more gradual variation in the phase shifts, with values approaching $0^\circ$ in the low-energy limit, may suggest the absence of bound states.

     
     The phase shifts of the charm-containing systems are presented in Figs.~\ref{Fig7}--\ref{Fig9}. As shown in Fig.~\ref{Fig7}, the $J=0$ $\Omega_c^{(*)}\Omega_c^{(*)}$ channels exhibit different scattering behaviors in the $SU(2)$ and $SU(3)$ models. In the $SU(2)$ ChQM, their phase shifts approach $0^\circ$ as $E_{\rm c.m.}\to 0$, whereas those in the $SU(3)$ ChQM approach $180^\circ$ and decrease rapidly with increasing energy. These results suggest that the $J=0$ channels are unbound in the $SU(2)$ ChQM but support bound states in the $SU(3)$ ChQM, in agreement with the corresponding binding-energy calculations. For $J=1$, the phase shifts approach $0^\circ$ in the low-energy limit within the $SU(2)$ ChQM, whereas those in the $SU(3)$ ChQM approach $180^\circ$, suggesting the absence of a bound state in the former and the presence of a bound state in the latter. For the $\Omega_{cc}^{(*)}\Omega_{cc}^{(*)}$ and $\Omega_{ccc}^*\Omega_{ccc}^*$ systems, shown in Figs.~\ref{Fig8} and \ref{Fig9}, respectively, the low-energy phase shifts approach $180^\circ$ only for the $J=0$ $\Omega_{cc}^*\Omega_{cc}^*$ channel in the $SU(3)$ ChQM and the $J=0$ $\Omega_{ccc}^*\Omega_{ccc}^*$ channel in both models, consistent with the corresponding bound-state calculations.
     
     The phase shifts of the bottom-containing systems are presented in Figs.~\ref{Fig10}--\ref{Fig12}. Since their overall scattering behaviors are similar to those of the corresponding charm-containing systems, they are not discussed further here.

From the calculated phase shifts, the scattering length $a_0$ and effective range $r_0$ of the
$\Omega\Omega$-like systems containing heavy quarks can be extracted using the effective-range expansion:
\begin{equation}
k\cot\delta = -\frac{1}{a_0}
+\frac{1}{2}r_0 k^2+\mathcal{O}(k^4),
\end{equation}
where $\delta$ is the scattering phase shifts,
$k=\sqrt{2\mu E_{\rm c.m.}}$ denotes the relative momentum,
$\mu$ is the reduced mass of the two baryons, and
$E_{\rm c.m.}$ represents the center-of-mass kinetic energy.
The binding energy $B'$ can then be estimated as
\begin{equation}
B'=-\frac{\hbar^2\alpha^2}{2\mu},
\end{equation}
where $\alpha$ is the binding momentum, determined by
\begin{equation}
r_0=\frac{2}{\alpha}
\left(1-\frac{1}{\alpha a_0}\right).
\end{equation}

If the scattering length is positive, it suggest the presence of a bound state in the corresponding channel. To avoid unnecessary repetition, Tables~\ref{tab7}--\ref{tab8} present only the scattering parameters and binding energies for the channels in which bound states are obtained.
 For the $\Omega_Q^{(*)}\Omega_Q^{(*)}$ and $\Omega_{QQ}^{(*)}\Omega_{QQ}^{(*)}$ systems, bound states are found only in the $SU(3)$ ChQM. Therefore, only the results from this model are presented. For the $\Omega_{QQQ}^*\Omega_{QQQ}^*$ systems, bound states are obtained in both the $SU(2)$ and $SU(3)$ ChQMs, with the first and second rows corresponding to the two models, respectively.

As shown in these tables, the binding energies estimated from the scattering parameters are close to those obtained from the bound-state calculations. For example, for the $J=0$ $\Omega_c\Omega_c$, the binding energy estimated from the scattering parameters is $-8.49$ MeV, compared with $-8.05$ MeV obtained from the bound-state calculation. 

\begin{table}[H]
    \centering
    \caption{Scattering length $a_0$, effective range $r_0$,
    binding energy $B'$, and the distance $R$
    of the charm-containing systems.}
    \label{tab7}
    \renewcommand{\arraystretch}{1.1}
    \begin{tabular}{lcccccc}
         \hline
           \hline
        &~~$J$ &~~particle &~~$a_0$ (fm) &~~$r_0$ (fm)
        &~~$B'$ (MeV) &~~$R$ (fm) \\
        \hline
        &~~\multirow{2}{*}{0} &~~${\Omega_{c}\Omega_{c}}$
        &~~$2.18170$ &~~$0.97758$ &~~$-8.49$ &~~$1.062$ \\
        &~~ &~~${\Omega^*_{c}\Omega^*_{c}}$
        &~~$1.64040$ &~~$0.86010$ &~~$-19.86$ &~~$1.048$ \\
        &~~\multirow{1}{*}{1} &~~${\Omega_{c}\Omega_{c}^*}$
        &~~$3.24460$ &~~$1.16860$ &~~$-2.87$ &~~$1.175$ \\
        \hline
        &~~0 &~~${\Omega_{cc}^*\Omega_{cc}^*}$
        &~~$3.03040$ &~~$1.19400$ &~~$-2.59$ &~~$1.543$ \\
        \hline
        &~~\multirow{2}{*}{0}
        &~~\multirow{2}{*}{${\Omega_{ccc}^*\Omega_{ccc}^*}$}
        &~~$3.15710$ &~~$1.23370$ &~~$-1.39$ &~~$1.349$ \\
        &~~ &~~ &~~$3.52540$ &~~$1.26000$ &~~$-1.06$ &~~$1.369$ \\
        \hline
          \hline
    \end{tabular}
\end{table}

\begin{table}[H]
    \centering
    \caption{Scattering length $a_0$, effective range $r_0$,
    binding energy $B'$, and the distance $R$
    of the bottom-containing systems.}
    \label{tab8}
    \renewcommand{\arraystretch}{1.1}
    \begin{tabular}{lcccccc}
        \hline
          \hline
        &~~$J$ &~~particle &~~$a_0$ (fm) &~~$r_0$ (fm)
        &~~$B'$ (MeV) &~~$R$ (fm) \\
        \hline
        &~~\multirow{2}{*}{0} &~~$\Omega_b\Omega_b$
        &~~$1.91096$ &~~$0.91140$ &~~$-11.83$ &~~$1.003$ \\
        & &~~$\Omega_b^*\Omega_b^*$
        &~~$1.53430$ &~~$0.81043$ &~~$-20.86$ &~~$1.014$ \\
        &~~\multirow{1}{*}{1} &~~${\Omega_b\Omega^*_{b}}$
        &~~$2.74000$ &~~$1.11510$ &~~$-4.14$ &~~$1.129$ \\
        \hline
        &~~\multirow{2}{*}{0} &~~$\Omega_{bb}\Omega_{bb}$
        &~~$13.23400$ &~~$1.35750$ &~~$-0.06$ &~~$1.570$ \\
        &~~ &~~$\Omega^*_{bb}\Omega^*_{bb}$
        &~~$2.31860$ &~~$1.05090$ &~~$-4.30$ &~~$1.183$ \\
        \hline
        &~~\multirow{2}{*}{0}
        &~~\multirow{2}{*}{${\Omega_{bbb}^*\Omega_{bbb}^*}$}
        &~~$4.17140$ &~~$1.22810$ &~~$-0.22$ &~~$1.344$ \\
        &~~ &~~ &~~$3.63600$ &~~$1.24110$ &~~$-0.32$ &~~$1.362$ \\
        \hline
          \hline
    \end{tabular}
\end{table}

Lyu $et~al$. also investigated these parameters for $\Omega_{ccc}\Omega_{ccc}$ system in the ${}^{1}S_0$ channel using lattice QCD~\cite{yl}. Without Coulomb repulsion, they obtained a scattering length of $1.57$ fm and an effective range of $0.57$ fm, corresponding to a binding energy of approximately $5.68$ MeV.
 Including Coulomb repulsion, the Coulomb-modified scattering length and effective range were approximately $-19$ and $0.45$ fm, respectively, suggesting that the system lies near the unitary limit.
  QDCSM calculation predicted much shallower bound states for the $\Omega_{ccc}\Omega_{ccc}$ and $\Omega_{bbb}\Omega_{bbb}$ systems, with binding energies of $-2.72$ and $-0.90$ MeV, respectively~\cite{full}. The corresponding scattering lengths were $2.5576$ and $2.4865$ fm, with effective ranges of $1.1301$ and $1.0760$ fm. The present ChQM calculations yield similarly shallow bound states, with binding energies of $-1.06$ and $-1.39$ MeV for the $\Omega_{ccc}^*\Omega_{ccc}^*$ system in the $SU(3)$ and $SU(2)$ ChQMs, respectively.
  
To further investigate the spatial structures of these bound states, we also calculate the distance ($R$) between the centers of mass of the two baryons, with the results presented in Tables~\ref{tab7}--\ref{tab8}. Most states have an larger than the combined size of the two baryons (1.036 fm), while a few have values close to this size. These results indicate that these states predominantly exhibit molecular configurations.

	\section{Summary}
	\label{22}

In this work, we have systematically investigated the possible existence of $S$-wave $\Omega\Omega$-like dibaryons containing different numbers of heavy quarks within the $SU(2)$ and $SU(3)$ chiral quark models. The effective potentials and binding energies are calculated using the RGM. Furthermore, the low-energy scattering properties are investigated through the scattering phase shifts, scattering lengths, and effective ranges. Finally, we also analyze the spatial structures of the predicted bound states.

The effective potential calculations show that the interactions between two baryons are influenced by both the total spin $J$ and the choice of quark model. In general, the attractive interactions tend to weaken with increasing $J$, making the lower-spin channels more favorable for bound-state formation. The $SU(3)$ ChQM generally produces stronger attractive interactions than the $SU(2)$ ChQM, mainly due to the additional scalar-meson exchange contributions. This enhancement is not observed in the fully heavy systems, where such contributions are absent. 

The bound-state calculations predict several possible dibaryon states. Most bound states are obtained within $SU(3)$ ChQM, except for fully heavy systems, which are bound in both two quark models.
The predicted bound states with binding energies (MeV) for different quantum numbers are listed as follows:
\begin{tabular}{@{}l@{\hspace{0.4cm}}l@{}}
\noindent $J=0$:\\
\shortstack[l]{
$\Omega_c\Omega_c$,
$-8.05\sim-8.49$}; &
\shortstack[l]{
$\Omega_b\Omega_b$, 
$-10.40\sim-11.83$}
\end{tabular}\\
\begin{tabular}{@{}l@{\hspace{0.4cm}}l@{}}
\shortstack[l]{
$\Omega_c^*\Omega_c^*$, 
$-20.34\sim-19.86$}; &
\shortstack[l]{
$\Omega_b^*\Omega_b^*$, 
$-22.18\sim-20.86$}
\end{tabular}\\
\begin{tabular}{@{}l@{\hspace{0.4cm}}l@{}}
\shortstack[l]{
$\Omega_{cc}^*\Omega_{cc}^*$, 
$-2.36\sim-2.59$}; &
\shortstack[l]{
$\Omega_{bb}\Omega_{bb}$, 
$-0.04\sim-0.06$}\\
$\Omega_{bb}^*\Omega_{bb}^*$, 
$-3.66\sim-4.30$\\
\end{tabular}\\
\begin{tabular}{@{}l@{\hspace{0.4cm}}l@{}}
\shortstack[l]{
$\Omega_{ccc}^*\Omega_{ccc}^*$, 
$\ -0.94\sim-1.39$;
}
&
\shortstack[l]{
$\Omega_{bbb}^*\Omega_{bbb}^*$, 
$\ -0.19\sim-0.32$
}
\end{tabular}\\
\begin{tabular}{@{}l@{\hspace{0.4cm}}l@{}}
\noindent $J=1$: \\
\shortstack[l]{
$\Omega_c\Omega_c^*$, 
$-2.62\sim-2.87$}; &
$\Omega_b\Omega_b^*$, 
$-3.88\sim-4.14$\\
\end{tabular}\\
The calculated binding energies show that most of these states are weakly bound. Moreover, the analysis of their spatial structures suggests that these predicted bound states exhibit molecular configurations.

The effective potential analysis, bound-state calculations, and low-energy scattering analysis yield consistent results regarding the possible existence of bound states. Some of these predictions are in qualitative agreement with lattice QCD results, although differences in the binding energies remain. 

With the discovery and continued study of heavy $\Omega$ baryons, the possible existence of heavy $\Omega\Omega$-like dibaryons deserves further attention. More theoretical studies using different methods, together with experimental searches, are needed to better understand these systems and determine whether the predicted bound states exist or not.

\acknowledgments{This work is supported partly by the National Natural Science Foundation of China under Contracts Nos. 12575088, 11675080, 11775118 and 11535005, and Postgraduate Research and Practice Innovation Program of Jiangsu Province under Grant No. 26CXJH3081.}

\end{document}